\documentclass[final,5p,times,twocolumn,authoryear]{elsarticle}

\usepackage{amssymb}
\usepackage{amsmath}
\usepackage{xcolor}
\usepackage[colorlinks=true,linkcolor=blue,citecolor=blue,urlcolor=blue]{hyperref}
\usepackage{xurl}
\journal{Computers \& Chemical Engineering}

\begin{document}

\begin{frontmatter}

\title{NMPC Tuning: A runtime-aware Bayesian Optimisation Approach}

\author[inst1]{Lipe Carmel}
\author[inst1]{Patrick Souza Lima}
\author[inst1]{Idelfonso Bessa dos Reis Nogueira}
\author[inst1]{Nadav Bar\corref{cor1}}
\cortext[cor1]{Corresponding author}
\ead{nadi.bar@ntnu.no}
\affiliation[inst1]{organization={Department of Chemical Engineering, Faculty of Natural Sciences, Norwegian University of Science and Technology},
            addressline={Sem Sælands vei 6},
            city={Trondheim},
            postcode={7491},
            country={Norway}}

\begin{abstract}
Tuning a nonlinear model predictive controller (NMPC) by Bayesian optimisation is expensive, because each candidate requires a closed-loop simulation whose cost depends on the controller being tested. Here, we propose a runtime-aware, multi-objective, multi-fidelity Bayesian optimisation (MFBO) workflow that shortens simulations and corrects them with a refitted cumulative-cost model, which extrapolates truncated closed-loop trajectories to full-horizon objectives. We compared MFBO with runtime-unaware, full-horizon Bayesian optimisation (SFBO) on a continuous bioreactor, using six paired replicates and a nominal $3$~h optimisation-phase solver-time budget. On the final full-fidelity sets, MFBO attained a larger hypervolume in every replicate, in both objective and log-objective space (median MFBO/SFBO ratio of $1.36$ for log-objectives). It completed a median of $26.0$ evaluations per solver hour, against $1.30$ for SFBO, and favoured controllers with shorter horizons and a median control-step computation time $28.0$ times lower. For the partial-simulation candidates selected for full-horizon verification, the omitted simulation tails accounted for $13.4\%$ of rerun time, with median extrapolation errors of $0.815\%$ (tracking) and $2.91\%$ (input variation). The results support the workflow when evaluations are expensive, partial trajectories are informative, and inexpensive controller structures retain acceptable performance, provided that selected controllers are verified at full fidelity.

\end{abstract}


\end{frontmatter}

\section{Introduction}

Nonlinear model predictive control (NMPC) computes control actions by solving a constrained dynamic optimisation problem at each sampling instant \citep{Mayne2000MPC,Rawlings2017MPC}. Its closed-loop behaviour depends on the prediction and control horizons, the state weights and the input penalties, and selecting these parameters requires balancing tracking against actuator activity while retaining an acceptable computation time \citep{Garriga2010MPCTuningReview}. The tuning problem mixes integer and continuous variables, and its performance measures are usually available only through closed-loop simulation. A single candidate can therefore require many nonlinear programme (NLP) solves before its quality is known.

Bayesian optimisation (BO) addresses expensive black-box problems by fitting a probabilistic surrogate and choosing evaluations through an acquisition function \citep{Jones1998EGO,Shahriari2016BOReview,Frazier2018BOTutorial}. In controller design, BO has been used to select LQR weights from closed-loop performance \citep{Marco2016LQRBO}, prediction models for performance-oriented MPC \citep{Piga2019PerformanceOrientedMPC}, and MPC design parameters under uncertainty through constrained BO in a stirred-tank reactor \citep{Sorourifar2021ConstrainedBOMPC}. Reference models have also been used to reduce the modelling effort in HVAC constraint-backoff tuning \citep{Lu2020MPCBO,Lu2021BOReferenceModels}, and multi-objective MPC tuning has been compared across evolutionary and swarm-based optimisers \citep{Stenger2023MPCParam}. Together, these studies establish closed-loop performance as a basis for automatic tuning.

The cost of a tuning evaluation, however, depends on the controller being tested. Longer horizons enlarge the online optimisation problem, and the closed-loop trajectory and constraint activity affect the work done at each step, so an equal number of evaluations can represent very different computational expenditure. Cost-aware BO accounts for this variation. \citet{Snoek2012PracticalBO} normalised the acquisition by the predicted evaluation duration, and later work adapted the cost preference during the search or used prior cost information in multi-objective settings \citep{Lee2020CostAwareBO,Abdolshah2019CostAwareMOBO}. NMPC adds a practical coupling, since a horizon that makes a tuning simulation expensive also raises the computation required each time the resulting controller is applied. Runtime weighting can therefore favour inexpensive controller structures as well as inexpensive evaluations.

Multi-fidelity BO offers a complementary route by combining cheap approximations with full-fidelity observations. A continuous fidelity variable can control the accuracy and expense of each evaluation \citep{Kandasamy2017BOCA}, and trace-aware methods use intermediate observations to inform further evaluations \citep{Wu2020TraceAwareMFKG}. In reactor design, continuous CFD mesh fidelities with cost-sensitive acquisition have been used to search reactor geometries, followed by experimental validation \citep{Savage2023MFReactor,Savage2024FlowReactor}, and simulations and experiments have been combined with asynchronous selection in battery design \citep{Folch2023MFAsyncBatch}. In multi-objective problems, multi-fidelity BO has used output-space entropy search \citep{Belakaria2020MFMOBO,Irshad2023MOMF} and noisy expected hypervolume improvement \citep{Daulton2021NEHVI,Balandat2020BoTorch}. These applications establish the value of cheaper approximations and the need to assess the returned design at the target fidelity.

For controller tuning, multi-fidelity BO has so far been applied to single-objective problems. \citet{Nobar2026GuidedMFBO} combined digital-twin simulations with robotic-drive measurements, corrected the simulated predictions with experimental data, and selected between information sources with a cost-aware acquisition function. A weighted sum merged the response metrics into one objective, so the trade-off between them was fixed before the search. Outside controller tuning, multi-fidelity BO with runtime-aware acquisition has been developed for CFD-based burner design, first with a continuous mesh fidelity and a calibrated runtime model \citep{Lima2026MFBOBurner}, and then in a multi-objective form that combines noisy expected hypervolume improvement, fidelity shaping and an online-calibrated cost proxy \citep{Lima2026MOMFBurner}. Multi-objective multi-fidelity BO has also been applied to laser-plasma acceleration \citep{Belakaria2020MFMOBO,Irshad2023MOMF}. None of these studies addressed controller tuning. For slow processes such as bioprocesses, physical experiments can take several days, which makes repeated experimental evaluations impractical. A simulation-based alternative is to vary the duration of a single closed-loop simulator. This yields a partial trajectory instead of a separate physical model, a type of information that has been exploited in freeze-thaw BO and learning-curve extrapolation \citep{Swersky2014FreezeThaw,Domhan2015LearningCurveExtrapolation}. Controller tuning also differs from these settings in one respect. The runtime of an evaluation depends on the controller parameters being tuned, and the same parameters set the cost of running the controller online.

In this work, we adapt runtime-aware multi-objective multi-fidelity BO (MFBO) to NMPC tuning. To the best of our knowledge, this is the first application of multi-objective multi-fidelity BO to controller tuning. We build on established components, namely noisy expected hypervolume improvement, a continuous fidelity variable and cost-normalised acquisition, and we do not propose a new general acquisition function. Tracking and input variation remain separate objectives, and the search selects horizons, weights and fidelity jointly. Two adaptations address the closed-loop setting. First, each objective is a cumulative sum of nonnegative closed-loop costs, so a truncated simulation reveals a partial sum. A cumulative-cost model, refitted during the search, estimates the fraction accumulated at the truncation time, and dividing by this fraction gives a full-horizon estimate. Second, a separate surrogate predicts evaluation time, so the runtime penalty favours inexpensive controller structures as well as inexpensive simulations. Compared with single-fidelity BO (SFBO), the workflow evaluates more candidate controllers per unit of solver time, achieves comparable or better full-fidelity hypervolume, and favours simpler controllers that execute faster. We demonstrate it on a nonlinear continuous bioreactor, where tuning must balance biomass tracking, input variation and controller computation time, and compare the resulting controllers with a published reference design \citep{Carmel2026JProCont}.

The remainder of this paper is organised as follows. Section~\ref{sec:casestudy} describes the bioreactor case study and the NMPC design. Section~\ref{sec:method} presents the MFBO workflow, and Section~\ref{sec:design} the experimental design. Results are reported in Section~\ref{sec:results} and discussed, with their limitations, in Section~\ref{sec:discussion}, followed by the conclusions.

\section{Case study}\label{sec:casestudy}

The plant is a nonlinear continuous stirred-tank bioreactor with states $\mathbf{x} = [V,\ X,\ S]$, namely the working volume $V$ in litres and the biomass and substrate concentrations $X$ and $S$ in $\mathrm{g\,L^{-1}}$, and three manipulated inputs $\mathbf{u} = [F_{\mathrm{in}},\ F_{\mathrm{m}},\ F_{\mathrm{out}}]$ in $\mathrm{L\,h^{-1}}$, where $F_{\mathrm{in}}$ is a substrate-containing feed at concentration $S_{\mathrm{in}}$, $F_{\mathrm{m}}$ is a substrate-free medium stream, and $F_{\mathrm{out}}$ is the outlet flow. The dynamics are
\begin{align}
\dot V &= F_{\mathrm{in}}+F_{\mathrm{m}}-F_{\mathrm{out}},\\
\dot X &= \left(-\frac{F_{\mathrm{in}}+F_{\mathrm{m}}}{V}+\mu(S)-k_d\right)X,\\
\dot S &= \frac{(S_{\mathrm{in}}-S)F_{\mathrm{in}}-SF_{\mathrm{m}}}{V}-\mu(S)X\,Y_{XS}^{-1},
\end{align}
with Monod growth rate $\mu(S) = \mu_{\max}\,S/(K_s + S)$. Parameter values are
$S_{\mathrm{in}} = 70\ \mathrm{g\,L^{-1}}$,
$\mu_{\max} = 0.273\ \mathrm{h^{-1}}$,
$K_s = 0.007\ \mathrm{g\,L^{-1}}$,
$k_d = 0.006\ \mathrm{h^{-1}}$,
and $Y_{XS} = 0.42042\ \mathrm{g\,g^{-1}}$ (biomass yield on substrate).

State constraints reflect the operating envelope of the bioreactor,
\[
V\in[0.5,\ 2]\ \mathrm{L},\quad
X\in[0,\ 50]\ \mathrm{g\,L^{-1}},\quad
S\in[0,\ 20]\ \mathrm{g\,L^{-1}}.
\]
The three actuators are bounded identically by
\[
u_i \in [0,\ 0.4]\ \mathrm{L\,h^{-1}},\quad i = 1, 2, 3,
\]
so that flowrates are non-negative and capped by their maximum capacity.

During tuning, the control objective is to drive the bioreactor to the steady-state target $(V_{sp},\ X_{sp},\ S_{sp}) = (1\ \mathrm{L},\ 20\ \mathrm{g\,L^{-1}},\ 5.16\times10^{-4}\ \mathrm{g\,L^{-1}})$, a high-density biomass operating point at nominal working volume. The matching state and input setpoints $(\mathbf{x}_{sp},\ \mathbf{u}_{sp})$ used in the NMPC objective of Section~\ref{sec:controller} are recovered by a steady-state solve of the plant equations at this target.

Each candidate controller is evaluated on two initial-condition scenarios, indexed by $s \in \{1, 2\}$, that share this target but start from different initial states,
\begin{align*}
\mathbf{x}_0^{(1)} &= [1.0\ \mathrm{L},\ 10\ \mathrm{g\,L^{-1}},\ 0\ \mathrm{g\,L^{-1}}]^\top,\\
\mathbf{x}_0^{(2)} &= [1.1\ \mathrm{L},\ 25\ \mathrm{g\,L^{-1}},\ 5\ \mathrm{g\,L^{-1}}]^\top.
\end{align*}
Scenario $s = 1$ is a growth problem. The working volume is at its setpoint, biomass is mid-range, and substrate is depleted, so growth must be triggered through the substrate feed $F_{\mathrm{in}}$. Scenario $s = 2$ is a recovery problem. All states are above their setpoints, so the controller relies on the substrate-free medium stream $F_{\mathrm{m}}$ and the outlet $F_{\mathrm{out}}$. Together the two scenarios exercise growth from below and regulation from above within a single evaluation, so that a tuning which holds $F_{\mathrm{m}}$ and $F_{\mathrm{out}}$ near constant values cannot score well on both.

Measurements carry additive Gaussian noise with standard deviations $[0.001,\ 0.1,\ 0.1]$ on $[V,\ X,\ S]$, clipped to nonnegative values before they are passed to the controller. One fixed noise realisation is used for every tuning evaluation, in both optimisation methods and all replicates, so that differences between candidates are not confounded with differences between noise draws. Including the noise during tuning discourages the optimiser from rewarding tunings whose performance depends on noise-free state access. The controller receives the clipped noisy measurement of the full state directly, without a state estimator, and its prediction model has the equations and parameters of the plant, so the study contains no parametric or structural mismatch. Only the integrators differ (Table~\ref{tab:settings}).

\section{Controller design}\label{sec:controller}

\subsection{NMPC}
At each control instant $k$, given the current measured state $\mathbf{x}_k$ and a setpoint pair $(\mathbf{x}_{sp}, \mathbf{u}_{sp})$, the controller computes a sequence of control moves $\{\mathbf{u}_{k+j}\}_{j=0}^{N_c-1}$ by solving the constrained nonlinear program
\begin{align}
\min_{\{\mathbf{u}_{k+j}\}_{j=0}^{N_c-1}}\;\;
& \sum_{j=0}^{N_p-1}\|\mathbf{x}_{k+j}-\mathbf{x}_{sp}\|_{\mathbf{Q}}^2
+ \sum_{j=0}^{N_c-1}\|\mathbf{u}_{k+j}-\mathbf{u}_{sp}\|_{\mathbf{R}_u}^2 \nonumber\\
& + \sum_{j=0}^{N_c-1}\|\Delta \mathbf{u}_{k+j}\|_{\mathbf{R}_{\Delta u}}^2
+ \left\|\begin{bmatrix} \mathbf{x}_{k+N_p}-\mathbf{x}_{sp}\\ \mathbf{u}_{k+N_c-1}-\mathbf{u}_{sp}\end{bmatrix}\right\|_{\mathbf{P}}^2,
\label{eq:nmpc_cost}
\end{align}
subject to
\begin{align}
& \mathbf{x}_{k+j+1}=f(\mathbf{x}_{k+j},\mathbf{u}_{k+j}), \label{eq:nmpc_dyn}\\
& \mathbf{x}_{k+j}\in\mathcal{X}, \label{eq:nmpc_xcon}\\
& \mathbf{u}_{k+j}\in\mathcal{U}, \label{eq:nmpc_ucon}\\
& \mathbf{u}_{k+j}=\mathbf{u}_{k+N_c-1},\quad j=N_c,\ldots,N_p-1. \label{eq:nmpc_block}
\end{align}
The objective~\eqref{eq:nmpc_cost} accumulates four terms over the prediction window. The first three are, respectively, the state-tracking penalty across the prediction window of length $N_p$, the input-magnitude penalty across the control window of length $N_c$, and the move-suppression penalty on consecutive input increments $\Delta \mathbf{u}_{k+j} = \mathbf{u}_{k+j} - \mathbf{u}_{k+j-1}$, where $\mathbf{u}_{k-1}$ is the input applied at the previous control instant. The state-tracking sum starts at $j = 0$, so its first term, $\|\mathbf{x}_{k}-\mathbf{x}_{sp}\|_{\mathbf{Q}}^2$, is fixed by the measured state and does not depend on the decision variables. The fourth term is a quadratic terminal cost evaluated at the end of the prediction horizon on the joint state-input pair. The input-blocking constraint~\eqref{eq:nmpc_block} holds the input constant at $\mathbf{u}_{k+N_c-1}$ beyond the control horizon, which is the standard parametrisation that decouples the move-freedom dimension from the prediction depth. The NLP~\eqref{eq:nmpc_cost}--\eqref{eq:nmpc_block} is solved in this work by sequential quadratic programming (SQP).

\subsubsection{Considerations for tuning the weight matrices}\label{sec:weight-considerations}
Two structural properties of the NMPC objective~\eqref{eq:nmpc_cost} constrain the choice of the diagonal weight matrices $\mathbf{Q}$, $\mathbf{R}_u$, and $\mathbf{R}_{\Delta u}$ independently of the procedure used to ultimately select their entries.

First, the diagonal entries of $\mathbf{Q}$, $\mathbf{R}_u$, and $\mathbf{R}_{\Delta u}$ scale the corresponding state- and input-direction blocks of the NMPC Hessian, so a wide range of weight magnitudes widens the range of its condition number. The SQP solver used here can lose accuracy and require more iterations on ill-conditioned subproblems. The search range of the weight exponents, six decades (Section~\ref{sec:problem}), is a compromise between representing both weak and dominant directions and keeping the subproblems tractable.

Second, a positive-definite input penalty, $\mathbf{R}_u \succ 0$ or $\mathbf{R}_{\Delta u} \succ 0$, adds curvature in the input directions of the objective~\eqref{eq:nmpc_cost}. Because the dynamics~\eqref{eq:nmpc_dyn} are nonlinear and the problem is constrained, this curvature does not by itself guarantee a unique minimiser of the nonlinear program. The term $\|\mathbf{u}_{k+j} - \mathbf{u}_{sp}\|_{\mathbf{R}_u}^2$ penalises the deviation of the input from its setpoint and therefore biases the controller toward a specific operating point in the input space, while $\|\Delta \mathbf{u}_{k+j}\|_{\mathbf{R}_{\Delta u}}^2$ penalises only the increment between consecutive inputs and therefore acts directly on the smoothness of the input sequence without biasing it toward any prescribed magnitude. In settings where smoothness is the primary objective and the operating-point bias of $\mathbf{R}_u$ is undesirable, it is common practice to set $\mathbf{R}_u = 0$ and tune $\mathbf{R}_{\Delta u} \succ 0$ alone, which keeps curvature in the input directions and removes three parameters from the search space. Both designs, $\mathbf{R}_u \succ 0$ together with $\mathbf{R}_{\Delta u} \succ 0$ and $\mathbf{R}_u = 0$ together with $\mathbf{R}_{\Delta u} \succ 0$, are admissible. This work uses the second in both optimisation methods (Section~\ref{sec:problem}).

\subsubsection{Terminal cost and LQR design}\label{sec:terminal}
The terminal cost matrix $\mathbf{P}$ is taken to approximate the infinite-horizon cost incurred when a locally stabilising feedback law is applied beyond the prediction horizon, following the terminal-cost construction used in stability analyses of MPC \citep{Mayne2000MPC,Rawlings2017MPC}. No terminal constraint set is imposed, so the construction motivates, but does not guarantee, closed-loop stability of the nonlinear plant. The locally stabilising law is a linear-quadratic regulator (LQR) designed on a linearisation of the plant at $\mathbf{x}_{sp}$, and the infinite-horizon cost is approximated by the corresponding linear infinite-horizon cost.

The LQR design weights $(\mathbf{Q}_{\mathrm{LQR}}, \mathbf{R}_{u,\mathrm{LQR}}, \mathbf{R}_{\Delta u,\mathrm{LQR}})$ are diagonal and were tuned offline by a closed-loop criterion on the nonlinear model. \ref{app:lqr} gives the procedure and the values. They are parametrised by $\boldsymbol{\theta}_{\mathrm{LQR}}$, the vector of base-ten logarithms of their diagonal entries, with the volume entry of $\mathbf{Q}_{\mathrm{LQR}}$ fixed at unity to set the overall scale. The linearised plant is written in the augmented incremental state-input form given below, which carries both input penalties in the design.

For any setpoint of interest, the LQR gain $\mathbf{K}$ is synthesised by re-solving the discrete-time algebraic Riccati equation at the corresponding linearisation point using these constant design weights. During tuning the setpoint is fixed, so the synthesis is performed once and the resulting $\mathbf{K}$ is reused for every candidate. In setpoint-tracking applications, $\mathbf{K}$ is resynthesised whenever the linearisation point changes.

The NMPC weights $(\mathbf{Q}, \mathbf{R}_u, \mathbf{R}_{\Delta u})$ that appear under the summations of the objective~\eqref{eq:nmpc_cost} generally differ from the LQR design weights, so $\mathbf{P}$ is defined by
\begin{equation}
\label{eq:Plyap}
\mathbf{P} = \mathbf{A}_{\mathrm{cl}}^\top \mathbf{P}\, \mathbf{A}_{\mathrm{cl}} + \bar{\mathbf{Q}},
\end{equation}
where
\begin{equation}
\label{eq:Qbar}
\bar{\mathbf{Q}} = \mathbf{S}_x^\top \mathbf{Q}\, \mathbf{S}_x + (\mathbf{S}_u - \mathbf{K})^\top \mathbf{R}_u (\mathbf{S}_u - \mathbf{K}) + \mathbf{K}^\top \mathbf{R}_{\Delta u} \mathbf{K},
\end{equation}
where $\mathbf{A}_{\mathrm{cl}}$ is the closed-loop matrix obtained by applying $\mathbf{K}$ to the augmented incremental plant, and $\mathbf{S}_x$, $\mathbf{S}_u$ are the state- and input-selection matrices defined below.

The augmented incremental plant is built as follows. The target $(\mathbf{x}_{sp}, \mathbf{u}_{sp})$ is the steady state of the plant at the requested $(V_{sp}, X_{sp})$ with $F_{\mathrm{m}} = 0$ and $F_{\mathrm{in}} = F_{\mathrm{out}}$. These two conditions remove the freedom of the underdetermined steady-state equations, and the remaining unknowns, $F_{\mathrm{in}}$ and the substrate setpoint $S_{sp}$, are found by a nonlinear equation solve, so that $\mathbf{x}_{sp} = [V_{sp},\ X_{sp},\ S_{sp}]^\top$. The plant is linearised at this target and discretised with a zero-order hold over $T_s$, giving $(\mathbf{A}_d, \mathbf{B}_d)$. With the augmented state $\boldsymbol{\zeta}_k$, the stacked vector of $\mathbf{x}_k - \mathbf{x}_{sp}$ and $\mathbf{u}_{k-1} - \mathbf{u}_{sp}$, and the input increment $\Delta\mathbf{u}_k = \mathbf{u}_k - \mathbf{u}_{k-1}$ as the new input,
\begin{equation}
\boldsymbol{\zeta}_{k+1} = \underbrace{\begin{bmatrix} \mathbf{A}_d & \mathbf{B}_d\\ \mathbf{0} & \mathbf{I}\end{bmatrix}}_{\mathbf{A}_{\zeta}}\boldsymbol{\zeta}_k
+ \underbrace{\begin{bmatrix} \mathbf{B}_d\\ \mathbf{I}\end{bmatrix}}_{\mathbf{B}_{\zeta}}\Delta\mathbf{u}_k,
\label{eq:augmented}
\end{equation}
and $\mathbf{S}_x = [\mathbf{I}\ \ \mathbf{0}]$ and $\mathbf{S}_u = [\mathbf{0}\ \ \mathbf{I}]$ select the state and input blocks of $\boldsymbol{\zeta}_k$. The LQR law is $\Delta\mathbf{u}_k = -\mathbf{K}\boldsymbol{\zeta}_k$, with $\mathbf{K}$ the discrete-time LQR gain of~\eqref{eq:augmented} for the stage cost $\|\mathbf{S}_x\boldsymbol{\zeta}_k\|^2_{\mathbf{Q}_{\mathrm{LQR}}} + \|\mathbf{u}_k - \mathbf{u}_{sp}\|^2_{\mathbf{R}_{u,\mathrm{LQR}}} + \|\Delta\mathbf{u}_k\|^2_{\mathbf{R}_{\Delta u,\mathrm{LQR}}}$. Since $\mathbf{u}_k - \mathbf{u}_{sp} = \mathbf{S}_u\boldsymbol{\zeta}_k + \Delta\mathbf{u}_k$, this cost contains a cross term between $\boldsymbol{\zeta}_k$ and $\Delta\mathbf{u}_k$. Written as $\boldsymbol{\zeta}_k^\top\mathbf{Q}_{\zeta}\boldsymbol{\zeta}_k + 2\boldsymbol{\zeta}_k^\top\mathbf{N}_{\zeta}\Delta\mathbf{u}_k + \Delta\mathbf{u}_k^\top\mathbf{R}_{\zeta}\Delta\mathbf{u}_k$, it has $\mathbf{Q}_{\zeta} = \mathbf{S}_x^\top\mathbf{Q}_{\mathrm{LQR}}\mathbf{S}_x + \mathbf{S}_u^\top\mathbf{R}_{u,\mathrm{LQR}}\mathbf{S}_u$, the state-input cross weight $\mathbf{N}_{\zeta} = \mathbf{S}_u^\top\mathbf{R}_{u,\mathrm{LQR}}$ and $\mathbf{R}_{\zeta} = \mathbf{R}_{u,\mathrm{LQR}} + \mathbf{R}_{\Delta u,\mathrm{LQR}}$, and $\mathbf{K}$ solves the discrete-time algebraic Riccati equation with this cross weight. Under the law, $\mathbf{A}_{\mathrm{cl}} = \mathbf{A}_{\zeta} - \mathbf{B}_{\zeta}\mathbf{K}$ and $\mathbf{u}_k - \mathbf{u}_{sp} = (\mathbf{S}_u - \mathbf{K})\boldsymbol{\zeta}_k$. Equation~\eqref{eq:Plyap} is therefore the discrete Lyapunov equation of this closed loop, and $\bar{\mathbf{Q}}$ is the stage cost of the NMPC weights evaluated along it. Since $\mathbf{K}$ is stabilising, $\mathbf{A}_{\mathrm{cl}}$ is Schur stable, and~\eqref{eq:Plyap} has a unique positive semidefinite solution for every candidate $(\mathbf{Q}, \mathbf{R}_u, \mathbf{R}_{\Delta u})$. $\mathbf{P}$ is linear in these weights. In the NMPC objective~\eqref{eq:nmpc_cost}, the terminal term is evaluated at the stacked vector of $\mathbf{x}_{k+N_p} - \mathbf{x}_{sp}$ and $\mathbf{u}_{k+N_c-1} - \mathbf{u}_{sp}$, the last predicted state and the last free input, which the blocking constraint~\eqref{eq:nmpc_block} holds until the end of the prediction. \ref{app:lqr} gives the design vector and the target $(\mathbf{x}_{sp}, \mathbf{u}_{sp})$ at $X_{sp} = 20~\mathrm{g\,L^{-1}}$ and $S_{sp} = 5.16\times10^{-4}~\mathrm{g\,L^{-1}}$.

\section{Runtime-aware multi-fidelity Bayesian optimisation}\label{sec:method}

\subsection{Problem formulation}\label{sec:problem}

NMPC tuning is cast as a bi-objective optimisation over the decision vector
\[
\boldsymbol{\theta} = \left[z,\ \theta_p,\ \theta_m,\ q_2,\ q_3,\ r_{\Delta u,1},\ r_{\Delta u,2},\ r_{\Delta u,3}\right],
\]
which combines a continuous evaluation-fidelity variable $z$, two integer horizon parameters and five continuous log-weight exponents. Write $\boldsymbol{\theta}=(z,\boldsymbol{\vartheta})$, where $\boldsymbol{\vartheta}$ contains the controller parameters only. MFBO uses the augmented input $\boldsymbol{\theta}$. SFBO uses $\boldsymbol{\vartheta}$ at fixed full fidelity. The horizons and weight matrices of~\eqref{eq:nmpc_cost} are not exposed to the optimiser directly. They are derived from $\boldsymbol{\theta}$ through a fixed encoding that is admissible for every point of the search space. The horizon parameters are integers in $\theta_p \in [0,\ 15]$ and $\theta_m \in [0,\ 7]$, and they map to
\[
N_c = \theta_m + 1,\qquad N_p = \theta_p + N_c,
\]
which enforces $N_c \ge 1$ and $N_p \ge N_c$. The admissible horizons are therefore $N_c \in [1,\ 8]$ and $N_p \in [N_c,\ N_c + 15]$, so the longest searched prediction horizon is $23$ steps, about $0.38$~h at $T_s = 1$~min, against $61$ steps (about $1.02$~h) for the reference controller of Section~\ref{sec:validation}. The bounds were fixed before optimisation, because this range was expected to be sufficient and it contains computationally simple controllers. The horizon comparisons therefore concern this search range and the terminal cost of Section~\ref{sec:terminal}. The weights are parametrised on a base-ten logarithmic scale,
\begin{align}
\mathbf{Q} &= \mathrm{diag}\!\left(1,\ 10^{q_2},\ 10^{q_3}\right), \label{eq:logQ}\\
\mathbf{R}_{\Delta u} &= \mathrm{diag}\!\left(10^{r_{\Delta u,1}},\ 10^{r_{\Delta u,2}},\ 10^{r_{\Delta u,3}}\right), \label{eq:logRdu}
\end{align}
with every exponent bounded in $[-3,\ 3]$, and $\mathbf{R}_u = 0$. The volume weight $Q_{11}$ is held at unity because a common positive scaling of $\mathbf{Q}$ and $\mathbf{R}_{\Delta u}$ scales $\mathbf{P}$ by the same factor through~\eqref{eq:Plyap}, and so scales the whole NMPC objective and leaves the control law unchanged. One weight can therefore fix the scale without loss of generality. Setting $\mathbf{R}_u = 0$ with $\mathbf{R}_{\Delta u} \succ 0$ selects the smoothness regime of Section~\ref{sec:weight-considerations}. The fidelity variable lies in $z \in [0.01,\ 1]$. The integer components are rounded after each candidate proposal. The other components are treated as continuous.

Each candidate is mapped, through closed-loop simulation, to the objective vector
\[
\mathbf{J}(\boldsymbol{\theta}) = \begin{bmatrix} J_{\mathrm{track}}(\boldsymbol{\theta})\\ J_{\Delta u}(\boldsymbol{\theta})\end{bmatrix},
\]
where $J_{\mathrm{track}}$ is a weighted sum of squared state deviations from the setpoint and $J_{\Delta u}$ is a sum of squared input increments, both over the closed-loop horizon and summed over the two initial-condition scenarios of Section~\ref{sec:casestudy}. Their definitions follow in Section~\ref{sec:mfeval}. The two objectives conflict. $J_{\mathrm{track}}$ rewards fast convergence to the setpoint, while $J_{\Delta u}$ rewards smooth actuator action. The acquisition function values expected hypervolume improvement in the objectives. The search therefore seeks a discrete approximation of their Pareto set without fixing a scalarisation in advance. The additional fidelity and runtime weights are defined in Section~\ref{sec:acq}.

\subsection{Multi-fidelity closed-loop evaluation}\label{sec:mfeval}

A candidate of fidelity $z$ is simulated for
\[
t_{\mathrm{sim}}(z)=10z\ \mathrm{h},\qquad
N(z)=\left\lceil \frac{t_{\mathrm{sim}}(z)}{T_s}\right\rceil + 1,\qquad
T_s=1\ \mathrm{min},
\]
so $z = 1$ is the full $10$~h horizon. The truncated objectives sum over both initial-condition scenarios,
\begin{align}
J_{\mathrm{track}}^{\mathrm{part}}(\boldsymbol{\theta}) &=
\sum_{s=1}^{2}\sum_{k=0}^{N(z)-1}\left\| \left(\mathbf{x}_{k,s}-\mathbf{x}_{sp}\right)\odot[10,\ 1,\ 1]\right\|_2^2, \label{eq:Jtrack_part}\\
J_{\Delta u}^{\mathrm{part}}(\boldsymbol{\theta}) &=
\sum_{s=1}^{2}\sum_{k=1}^{N(z)-1}\left\|\mathbf{u}_{k,s}-\mathbf{u}_{k-1,s}\right\|_2^2, \label{eq:JTV_part}
\end{align}
The factor ten on the volume residual in~\eqref{eq:Jtrack_part} is a fixed scaling chosen to balance volume and biomass deviations, which have different numerical magnitudes. Because the residual is squared, this gives the squared volume error a factor of $100$. The scaling is common to both methods and is separate from the tunable controller weight matrix $\mathbf{Q}$.
The full-horizon estimates passed to the optimiser are
\begin{equation}
J_{i}(\boldsymbol{\theta}) = \frac{J_{i}^{\mathrm{part}}(\boldsymbol{\theta})}{\phi_{i}(z)},
\qquad i \in \{\mathrm{track},\ \Delta u\}.
\label{eq:Jhat}
\end{equation}
The cumulative-cost model $\phi_i(z)$ estimates the fraction of the full-horizon objective accumulated by fidelity $z$. Dividing the observed partial sum by this fraction extrapolates the objective to the full simulation horizon. It is modelled by the regularised incomplete beta function, where regularised denotes normalisation by the complete beta function, $I_z(a,b)=B_z(a,b)/B(a,b)$,
\begin{equation}
\phi_i(z) = I_z(a_i,\ b_i),\qquad a_i > 0,\ b_i > 0,
\label{eq:phi}
\end{equation}
one per objective. For every admissible $(a_i, b_i)$, this form is monotonically increasing on $[0,1]$ and satisfies $\phi_i(0) = 0$ and $\phi_i(1) = 1$. Hence $0 \leq \phi_i(z) \leq 1$, consistent with partial sums of nonnegative quadratic costs being nondecreasing and no greater than the full-horizon total. A full-fidelity evaluation is divided by exactly one. At $a_i = b_i = 1$, the model reduces to $\phi_i(z) = z$, which represents objective accumulation at a constant average rate over simulated time. Each control step then contributes, on average, the same amount to the objective, so half the simulation accounts for approximately half the total. This provides a simple starting assumption when the available trajectories give little evidence for a different accumulation pattern.

The parameters are fitted separately for each objective to the observed cumulative-cost trajectories. Evaluation $j=1,\dots,M$ supplies $n_j$ retained samples at fidelities $z_{jk}$. Define $v_j(z)=\log J^{\mathrm{part}}_{i,j}(z)-\log\phi_i(z)$, where $J^{\mathrm{part}}_{i,j}(z)$ is the observed cumulative cost. The model approximates this log-cost by $c_j+\log\phi_i(z)$, with a free offset $c_j$ for each evaluation and shared parameters $(a_i,b_i)$. Eliminating each offset by its least-squares value gives the profile cost
\begin{equation}
\begin{aligned}
L(a_i,b_i) &= \frac{1}{N}\sum_{j=1}^{M}\sum_{k=1}^{n_j}
\left[v_j(z_{jk})-\frac{1}{n_j}\sum_{\ell=1}^{n_j}v_j(z_{j\ell})\right]^2\\
&\quad +\lambda\left[(a_i-1)^2+(b_i-1)^2\right],
\end{aligned}
\label{eq:phifit}
\end{equation}
where $N=\sum_{j=1}^{M}n_j$. The first term compares the observed and model log-trajectory shapes after removing their respective means within each evaluation. Each retained sample has equal weight. The Supplementary Material gives the full derivation of the two-parameter profile cost. The second term favours the constant-rate model while allowing nonlinear accumulation in the recorded trajectories. This fitting penalty is separate from the normalisation in the regularised incomplete beta function. The strength $\lambda$ is selected from $\{0,\ 10^{-2},\ 1,\ 10^{2}\}$ by five-fold cross-validation over evaluations, scored by the unregularised cost on the held-out evaluations. Samples below $z = 0.1$ are excluded from the fit, because the first few steps of an evaluation dominate the logarithm of its cumulative cost. Such evaluations still receive the correction~\eqref{eq:Jhat}. The first fit uses the initialisation-phase evaluations alone. The model is refitted after every five optimisation iterations, and before each proposal every stored evaluation is reestimated with the current fit, so the training data of the Gaussian-process model are always expressed with the latest cumulative-cost model. Each full-fidelity initialisation-phase evaluation also contributes three truncated copies of itself, at $z \in \{0.25,\ 0.5,\ 0.75\}$, read from its stored cost and solver-time trajectories without need for additional simulations.

The estimates~\eqref{eq:Jhat} enter the objective surrogate as observations at the evaluated augmented input $\boldsymbol{\theta}$, with the homoscedastic Gaussian noise term of the surrogate. The fitted $\phi_i$ is used as a point estimate. Its parameter uncertainty and the error of the extrapolation are not propagated into the objective surrogate. Within each objective GP, truncated and full-fidelity observations share a homoscedastic noise variance. The GP posterior uncertainty therefore does not explicitly quantify uncertainty in the cumulative-cost model. The construction also assumes that one normalised accumulation profile $\phi_i$ per objective describes all controllers. Monotonicity of the cumulative cost does not imply this, so the accuracy of the profile is checked against full-fidelity reruns in Section~\ref{sec:res_fidelity}.

\subsection{Surrogates and acquisition function}\label{sec:acq}

The surrogate and acquisition settings are summarised in Table~\ref{tab:settings}.

Two Gaussian-process (GP) surrogates are refitted at every iteration from all accumulated evaluations. $\mathcal{M}_{\mathrm{obj}}$ maps $\boldsymbol{\theta}$ to $\mathbf{y} = -\mathbf{J}$, and $\mathcal{M}_{\log t}$ maps $\boldsymbol{\theta}$ to the logarithm of the solver time $t$ of the evaluation, the sum of the computation times of its control steps. Both surrogates use input normalisation to the box bounds and output standardisation, and their hyperparameters are fitted by exact marginal log-likelihood maximisation in BoTorch \citep{Balandat2020BoTorch}.

The base acquisition function is the noisy expected hypervolume improvement \citep{Daulton2021NEHVI} computed from $\mathcal{M}_{\mathrm{obj}}$, implemented in BoTorch in the numerically stable logarithmic form qLogNEHVI \citep{Ament2023LogEI}. The objective surrogate is trained on the negated objectives, $\mathbf{y}=-\mathbf{J}$. The acquisition reference point is updated from the current data as $r_j = y_{j,\min} - 0.2\,(y_{j,\max}-y_{j,\min})$. For MFBO it is augmented in the log domain with a fidelity bias and a runtime penalty, the latter in the spirit of cost-normalised acquisition \citep{Snoek2012PracticalBO},
\begin{align}
\log \alpha(\boldsymbol{\theta}) &=
\mathrm{qLogNEHVI}(\boldsymbol{\theta})
+ \log\!\left(a_z(z)+\varepsilon\right) \nonumber\\
&\quad - \log\!\left(\mathbb{E}[t(\boldsymbol{\theta})]+\varepsilon\right),\label{eq:acq}\\
a_z(z)&=\exp\!\left(-\frac{(1-z)^2}{2\ell_z^2}\right),\label{eq:az}
\end{align}
with $\ell_z = 0.25$ controlling the width of the fidelity bias and $\varepsilon = 10^{-6}$ providing numerical stabilisation. Both values were fixed before optimisation. Apart from the numerical stabiliser $\varepsilon$, $\alpha$ is the expected hypervolume improvement multiplied by the fidelity bias and divided by the predicted mean solver time. Since $\mathcal{M}_{\log t}$ treats $\log t$ as Gaussian, the runtime weight uses the reciprocal of the predicted mean time, not the posterior mean of inverse time. The mean is computed in lognormal form, $\mathbb{E}[t] = \exp(\mu_{\log t} + \tfrac{1}{2}\sigma^2_{\log t})$, lower-bounded by the smallest observed solver time.

For MFBO, qLogNEHVI is evaluated at the proposed augmented input $\boldsymbol{\theta}=(z,\boldsymbol{\vartheta})$. Expected hypervolume improvement is assessed against the previously evaluated controller and fidelity combinations. These comparison points retain the fidelities at which they were evaluated. Neither candidates nor baseline inputs are projected to $z=1$. Although the corrected observations estimate full-horizon costs, the surrogate can retain dependence on $z$. The acquisition and its fidelity weighting therefore provide a heuristic fidelity-selection rule, not an explicit valuation of improvement at full fidelity.

In NMPC, the runtime penalty also acts on the controller. The solver time of an evaluation grows with the horizons of the controller it simulates, so the penalty can lower the acquisition value of computationally expensive controllers as well as of longer simulations. Step time therefore enters the search as a preference in addition to the two objectives. The search does not compute a three-objective Pareto front, and expensive controllers with better tracking can receive less exploration than cheap ones. The acquisition function is maximised by multistart gradient search over a continuous relaxation of the search space, after which the integer components are rounded (Table~\ref{tab:settings}).
\subsection{Optimisation procedure}\label{sec:algo}

An optimisation run starts with an initialisation phase of five evaluations drawn from a scrambled Sobol sequence over the search space, all at $z = 1$. It then repeats four steps until the solver time charged to the optimisation phase reaches its budget. It refits the surrogates (and, every five iterations, the cumulative-cost model), maximises the acquisition function, evaluates the candidate in closed loop, and adds the result to the data. The budget is checked before each proposal, so the evaluation that crosses it counts in full. A control step whose computation time exceeds $1.1\,T_s$ ends the evaluation as real-time infeasible. Such an evaluation is charged its elapsed solver time and recorded as a point just beyond the worst observed value of each objective, so that it is dominated and not proposed again.

\section{Experimental design}\label{sec:design}

\subsection{Optimisation methods and paired replicates}\label{sec:arms}

Two methods were compared on the same controller-tuning problem. MFBO selected both the controller parameters and the simulation fidelity using the runtime-aware acquisition function~\eqref{eq:acq}, with the cumulative-cost model refitted during optimisation. SFBO searched the same controller-parameter space at full fidelity using unweighted qLogNEHVI, without a runtime surrogate. MFBO also used truncated records extracted from the shared initialisation trajectories. The comparison therefore assessed the MFBO workflow as a whole (runtime-aware acquisition, truncated simulations and learned cost extrapolation) rather than the contribution of any component in isolation.

The comparison comprised Replicates~1--6, each containing one SFBO optimisation run and one MFBO optimisation run. Each replicate used its own numerical random-seed setting for the Sobol stream, GP initialisation, acquisition multistarts and cross-validation folds. The mapping is given in Supplementary Table~S1. Within a replicate, both methods received the same five full-fidelity initialisation-phase evaluations.

MFBO additionally used truncated records from these shared trajectories (Section~\ref{sec:mfeval}). These correlated records required no additional simulations and did not count as separate evaluations. The plant model, initial-condition scenarios and measurement-noise realisation were common to both methods and all replicates. The replicates therefore measured the variation of each optimiser across initialisation data.

\subsection{Initial-condition scenarios and budget accounting}

Each controller evaluation combined the two initial-condition scenarios defined in Section~\ref{sec:casestudy}. Both scenarios used the tuning setpoint, but one approached it from below in biomass with depleted substrate, whereas the other started above the target state. The tracking and input-variation objectives accumulated contributions from both scenarios. Thus, a candidate was assessed by its combined performance on both initial states, rather than by a separate optimisation for each scenario.

Each optimisation run received a nominal budget of $3$~h of charged solver time after shared initialisation. The budget was checked between iterations. If the limit was reached during an iteration, that iteration was completed and its evaluation counted in full. Consequently, the realised optimisation-phase solver time could exceed the nominal budget. Initialisation and subsequent full-fidelity verification were outside this budget and were reported separately.

Charged solver time was the sum of the recorded control-step computation times over an evaluation, including measurement processing and plant integration within each step (Section~\ref{sec:setup}). It was not wall-clock time for the optimisation run. Surrogate fitting, acquisition optimisation and data exchange were excluded from the budget. Their overhead was reported separately in Section~\ref{sec:res_anytime}.

\subsection{Full-fidelity verification and comparison sets}

After optimisation, two estimated Pareto fronts were computed within each MFBO replicate using its optimisation-phase evaluations only. One used the objective estimates recorded when each candidate was evaluated. The other used estimates recomputed with the final cumulative-cost model. The partial-simulation candidates ($z<1$) belonging to either front, $55$ across the six replicates, were rerun at full fidelity under the original simulation conditions. Shared initialisation evaluations were already at full fidelity and did not require verification. These reruns checked the extrapolated objective values. They were not additional optimisation proposals and were not charged to the nominal optimisation budget.

The final SFBO set within each replicate contained its shared initialisation-phase evaluations and its optimisation-phase evaluations, all at full fidelity. The final MFBO set contained the shared initialisation-phase evaluations and the MFBO evaluations for which full-fidelity values were available, either from the original evaluation or from verification. A separate Pareto front was computed from each method's final set. All final-front hypervolume comparisons used these full-fidelity values, not the extrapolated estimates used during the search.

Hypervolume was computed for both the objectives $J_i$ and the log-objectives $\log_{10}J_i$. The results span several orders of magnitude, making log-objectives more informative for comparing and interpreting relative changes. Hypervolume in objective space is reported alongside it using the same objectives as the optimiser. All replicates, both methods and all assessment times used one fixed reference point. It was computed retrospectively from the pooled final full-fidelity sets, taking the worst value of each objective plus $0.2$ times its pooled range. In the figures, MF denotes MFBO, SF denotes SFBO, and DOE denotes the initialisation-phase evaluations.

\subsection{Reference controller and setpoint schedule}\label{sec:validation}

The tuned controllers were compared with the reference NMPC of \citet{Carmel2026JProCont}, with $N_c = 6$, $N_p = 61$, $\mathbf{Q} = \mathrm{diag}(10,\ 1,\ 1)$, $\mathbf{R}_u = 0$, $\mathbf{R}_{\Delta u} = \mathrm{diag}(10,\ 10,\ 10)$ and $\mathbf{P} = 0$, referred to below as the benchmark. The benchmark retains its published design, including a prediction horizon outside the searched range and no terminal cost. It provides an engineering reference for the attainable compromises, rather than a comparison of tuning methods applied to the same controller structure. The benchmark was first evaluated on the tuning problem of Section~\ref{sec:casestudy} at $X_{sp} = 20~\mathrm{g\,L^{-1}}$ and $S_{sp} = 5.16\times10^{-4}~\mathrm{g\,L^{-1}}$, with the same initial-condition scenarios and noise realisation as the tuned controllers.

To test transferability outside the tuning problem, the frontier controllers of both methods and the benchmark were then simulated under different operating conditions. The bioreactors were simulated on a $30$~h schedule, with $X_{sp} = 7$, $13$ and $16~\mathrm{g\,L^{-1}}$ in three successive segments of equal duration, $V_{sp} = 1$~L throughout and initial state $\mathbf{x}_0 = [1,\ 2,\ 2]^\top$. At every setpoint change, the tuned controllers rebuilt their LQR gain and terminal weight $\mathbf{P}$ by linearising the plant at the steady state of the new $X_{sp}$, as described in Section~\ref{sec:terminal}. The benchmark kept $\mathbf{P} = 0$. These tests used the nominal plant and the shared noise realisation. They did not assess model mismatch or fresh noise draws. Cases~1 and~2 test each retained controller under two substrate-reference policies on this unseen schedule. In case~1, $S_{sp}$ is the steady-state substrate concentration of the current segment target, $2.08\times10^{-4}$, $2.87\times10^{-4}$ and $3.54\times10^{-4}~\mathrm{g\,L^{-1}}$ for the three segments. In case~2, $S_{sp}$ follows the transient rule of \citet{Carmel2026JProCont}, recomputed at every control instant from the current biomass of the plant,
\[
S_{sp}(X) = \min\!\left(3\ \mathrm{g\,L^{-1}},\ 2\,(X_{sp} - X)\right).
\]
Because the substrate setpoint differs between the cases, the schedule is scored by the biomass error $J_X$, the sum of squared deviations of the true biomass from the scheduled $X_{sp}$ over the $30$~h, together with $J_{\Delta u}$. A controller is counted as outside the band of a segment when its true biomass at the last sample of that segment differs from the $X_{sp}$ of the segment by more than $5\%$ of that $X_{sp}$.

Controllers are counted by the method that produced them, and initialisation-phase controllers separately. Of the $48$ MFBO and $16$ SFBO frontier controllers, $46$ and $12$ came from the optimisation phase of the method. The others are four initialisation-phase controllers, two of which lie on the fronts of both methods. The controllers entering these transferability cases were selected from the tuning-problem frontiers. Their inclusion did not depend on a new Pareto filter on the schedule costs.

\subsection{Computational setup}\label{sec:setup}

The closed-loop simulations ran in MATLAB, with the NLP of each control step solved by \texttt{fmincon} with derivatives supplied by the controller, and the plant integrated by \texttt{ode45} between steps. The optimisation logic ran in Python with BoTorch. Table~\ref{tab:settings} lists the settings of both parts. All computations used one computer (Intel Core i9-14900KF, 24 cores, 64~GB memory) with at most four concurrent evaluations, one core left free and one single-threaded MATLAB process per evaluation. 

An evaluation interrupted by an error, timeout or real-time infeasibility would have been recorded by the rule in Section~\ref{sec:algo}. The returned control input was applied even when the solver stopped without confirming first-order optimality, for example because successive solution updates became too small. This does not necessarily imply infeasibility, but completing an evaluation does not guarantee that every control step met the optimality tolerance.

\begin{table}[ht]
\centering
\caption{Settings of the closed-loop simulation and of the optimisation, identical in both methods unless stated.}
\label{tab:settings}
\footnotesize
\begin{tabular}{p{0.38\linewidth}p{0.52\linewidth}}
\hline
Item & Setting \\
\hline
NLP formulation & multiple shooting, warm start from the previous solution \\
NLP solver & \texttt{fmincon} SQP, step tolerance $10^{-7}$, optimality tolerance $10^{-6}$, at most $100$ iterations \\
Derivatives & analytic objective gradient, continuity Jacobian by central differences, one shooting interval at a time \\
Prediction model & Runge--Kutta--Fehlberg (RKF45) integration over each $T_s$ \\
Plant & \texttt{ode45}, nonnegative $X$ and $S$ \\
Surrogates & \texttt{SingleTaskGP}, Mat\'ern $5/2$ kernel with ARD, inputs normalised to the bounds, outputs standardised, exact marginal likelihood \\
Objective surrogate input & MFBO uses $\boldsymbol{\theta}=(z,\boldsymbol{\vartheta})$, SFBO uses controller-only input $\boldsymbol{\vartheta}$ \\
Runtime surrogate & MFBO only, on $\log t$ \\
Acquisition & qLogNEHVI, $128$ quasi-Monte Carlo samples, batch size $1$, $20$ restarts from $1024$ raw samples, integers rounded after optimisation \\
Software & BoTorch 0.18.1, GPyTorch 1.15.2, PyTorch 2.13.0 (CPU, one thread) \\
\hline
\end{tabular}
\end{table}

\section{Results}\label{sec:results}

\subsection{Final Pareto fronts and sampling efficiency}

The final Pareto fronts describe the trade-off between tracking accuracy and input variation among the controllers found by each method. At the nominal $3$~h optimisation-phase solver-time budget, MFBO had larger full-fidelity hypervolume in all six replicates for both objectives and log-objectives. The MFBO/SFBO ratios ranged from $1.0005$ to $1.146$ for objectives and from $1.15$ to $2.02$ for log-objectives. Supplementary Table~S2 gives the paired results.

The smaller objective-space ratios partly reflect the reference point, which is set by the largest pooled objective values. Both methods dominate a large common area relative to this point, making differences among useful controllers a small fraction of the total hypervolume. Log-objective hypervolume highlights relative improvements, while controller selection requires acceptable tracking and input variation together.

MFBO also led in all six replicates when evaluations ending after the nominal budget were excluded. No evaluation failed, timed out or was aborted as real-time infeasible.

MFBO completed $14$ to $149$ optimisation-phase evaluations per replicate, compared with $3$ to $11$ for SFBO. Supplementary Table~S3 gives the corresponding evaluation rates. Section~\ref{sec:res_speed} examines the evaluation costs and controller horizons associated with this higher throughput.

\begin{figure}[ht]
    \centering
    \includegraphics[width=\linewidth]{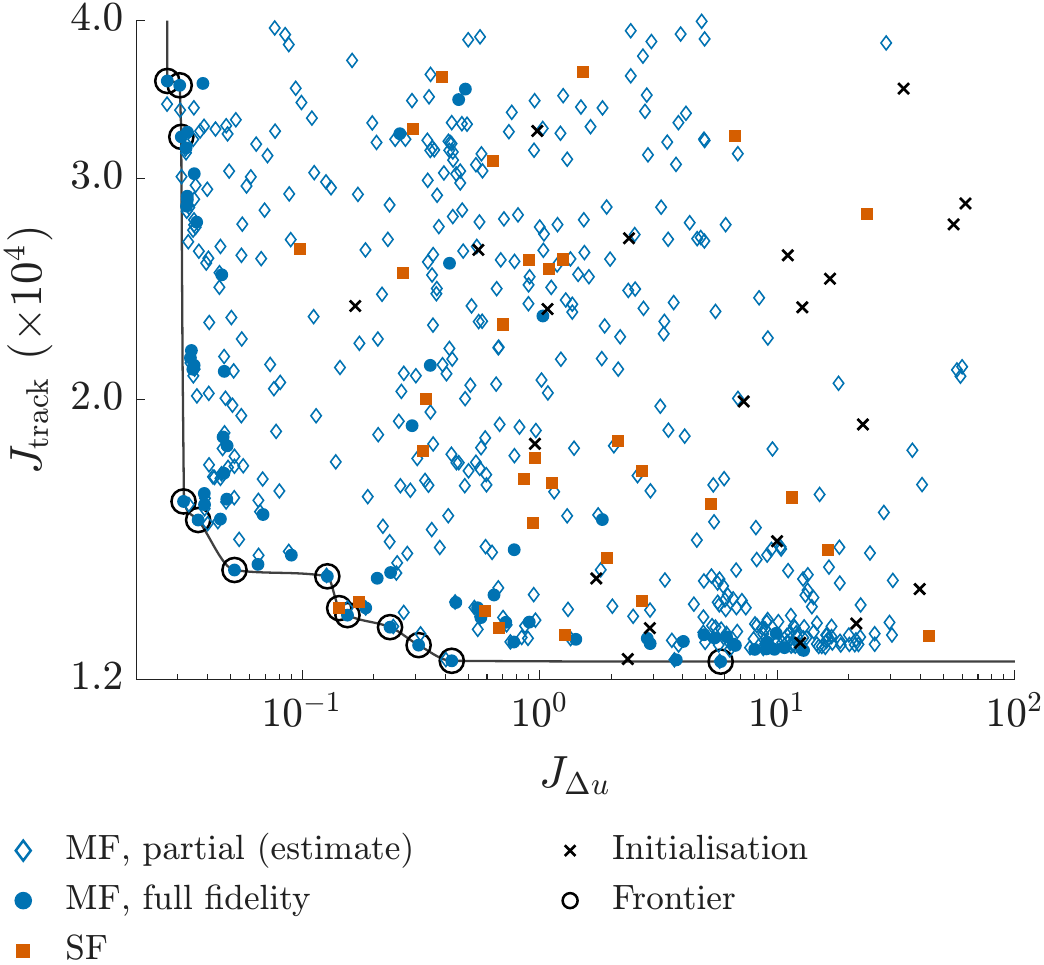}
    \caption{Evaluations from the six replicates in objective space, within the displayed limits. Diamonds denote partial MFBO evaluations extrapolated with the final cumulative-cost model. Filled circles denote MFBO evaluations run or rerun at full fidelity. Squares denote full-fidelity SFBO evaluations. Black crosses denote shared full-fidelity initialisation evaluations. Black rings mark the pooled frontier, obtained by dominance filtering after pooling the full-fidelity data across methods and replicates, rather than by combining the per-replicate frontiers. Only full-fidelity values define frontier membership and hypervolume. The shape-preserving interpolation behind the markers is a visual guide.}
\label{fig:front_pooled}
\end{figure}

Figure~\ref{fig:front_pooled} shows the pooled evaluations. Of the $13$ controllers on the frontier obtained by combining all full-fidelity evaluations across methods and replicates, $12$ came from MFBO and one from SFBO.

MFBO attained a lower minimum input variation in every replicate, while its best tracking was no worse than SFBO's (Supplementary Table~S2). These minima can belong to different controllers, so they do not establish a smoothness advantage at matched tracking.

To compare smoothness under the same tracking requirement, we imposed an upper limit on $J_{\mathrm{track}}$ relative to the benchmark in Section~\ref{sec:res_bench}. For each method and replicate, we selected the full-fidelity controller with the lowest $J_{\Delta u}$ among those meeting this limit. With tracking costs at most $5\%$ above the benchmark, MFBO had a qualifying controller in all six replicates, compared with two for SFBO. In those two replicates (Replicates~2 and~5), both methods selected the same shared initialisation-phase controller. Near the benchmark's tracking performance, MFBO's main advantage was therefore meeting the requirement more consistently.

MFBO's smoothness advantage became more consistent as the tracking limit increased. With a limit $25\%$ above the benchmark, MFBO was smoother in four of the five paired comparisons. At twice the benchmark tracking cost, both methods qualified in all six replicates, and MFBO was smoother in every one, with a median SFBO/MFBO ratio of $J_{\Delta u}$ of $14.9$. Supplementary Table~S4 gives the results at all tracking limits. The ratios compare sums of squared input increments rather than flow-change amplitudes.

\subsection{Hypervolume against solver time}\label{sec:res_anytime}

\begin{figure*}[t]
    \centering
    \includegraphics[width=0.75\linewidth]{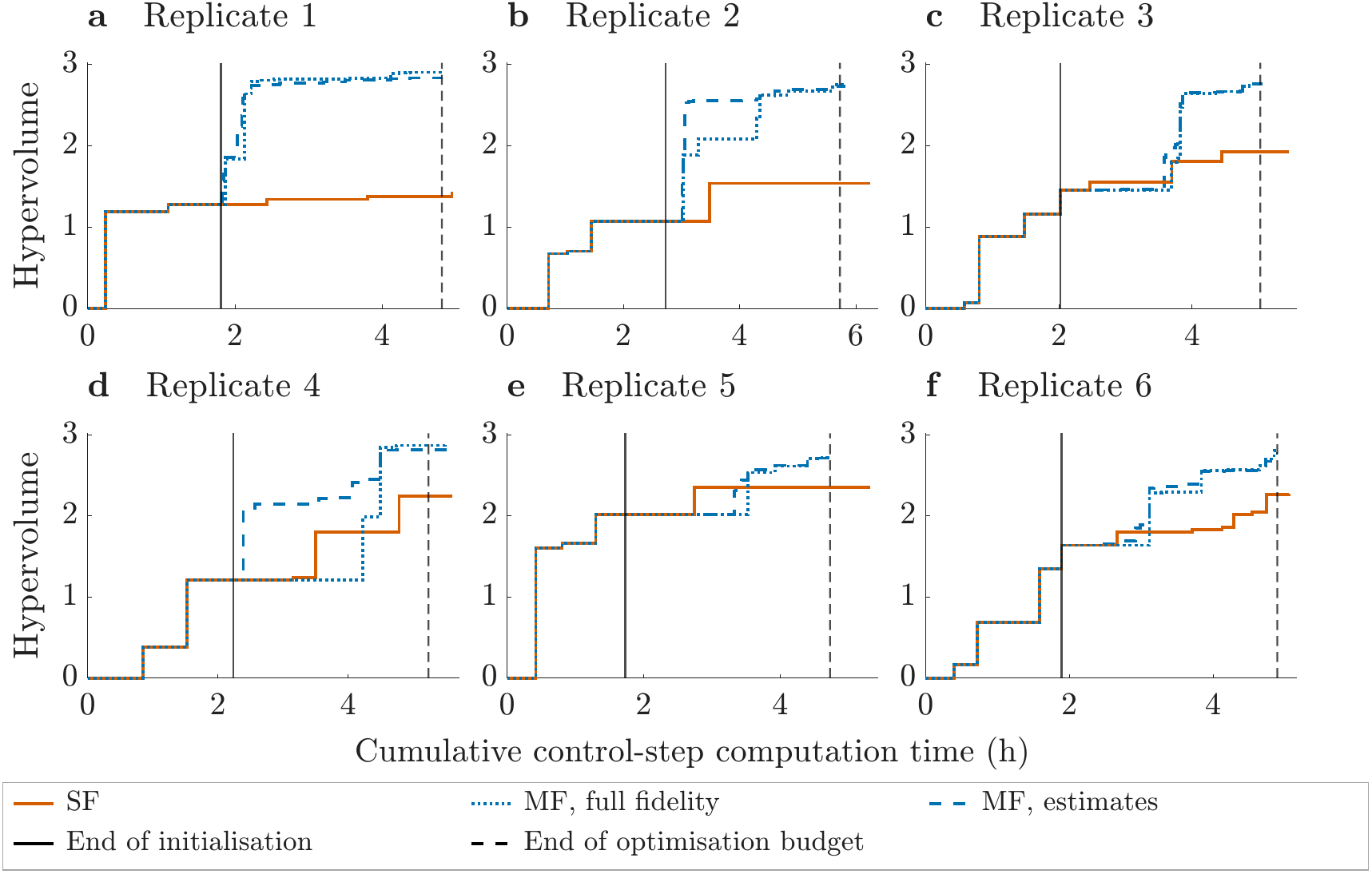}
    \caption{Hypervolume of the log-objectives against cumulative control-step computation time, including initialisation, one panel per replicate. Optimisation overhead is excluded from both the curves and the vertical-line positions. The solid vertical line marks the end of initialisation, and the dashed vertical line is $3$~h later, marking the nominal optimisation budget. The final iteration counted in full, so curves may extend beyond this line. All panels use the same fixed reference point. SF is solid and MF, full fidelity, is dotted. Both use full-fidelity objective values. MF, estimates, is dashed and shows estimates used during the search. For controllers verified later, full-horizon values are plotted at the completion time of the original partial evaluation. Verification time is excluded.}
\label{fig:hv_time}
\end{figure*}

Figure~\ref{fig:hv_time} shows log-objective hypervolume using the fixed reference point. The time axis sums control-step computation time, including initialisation but excluding optimisation overhead. The solid vertical line marks the end of initialisation, and the dashed line is $3$~h later, marking the nominal optimisation budget. The final iteration counted in full, so curves can extend beyond this line. Full-horizon objectives obtained through later verification are plotted at the completion time of the original evaluation. Verification time is excluded. After $1$~h of optimisation, MFBO led in two replicates, SFBO in three, and one was a tie. After $2$~h and $3$~h, MFBO led in all six. The curve based on MFBO estimates often rose earlier.

When verification time was charged immediately after each original evaluation, MFBO still had larger hypervolume in all six replicates at $3$~h for both objectives and log-objectives. Resuming each verification run from the state saved at the end of its original evaluation requires only the remaining part of the horizon, and MFBO's solver time including verification would then have ranged from $15.49\%$ less to $0.51\%$ more than that of SFBO per replicate.

Table~\ref{tab:opttime} shows that MFBO's higher evaluation throughput was retained when optimisation overhead was included. Model fitting and acquisition accounted for about $6\%$ of MFBO's total computation time. Across the six replicates, the summed optimisation time was $19.54$~h for MFBO and $20.23$~h for SFBO, despite MFBO evaluating substantially more controllers.

\begin{table}[ht]
\centering
\caption{Optimisation time summed over the six replicates, excluding initialisation simulations and verification. Totals include optimisation overhead and the complete final iteration, even when it exceeded the per-run $3$~h solver-time budget. Percentages are shares of the total time. Note that SFBO has no cost-surrogate fit.}
\label{tab:opttime}
\footnotesize\setlength{\tabcolsep}{3pt}
\begin{tabular}{lrr}
\hline
 & SFBO & MFBO \\
\hline
Closed-loop solver time (\%) & $99.90$ & $94.03$ \\
Acquisition (\%) & $0.09$ & $3.73$ \\
Cost-surrogate refits (\%) & -- & $1.39$ \\
GP refits (\%) & $<0.01$ & $0.85$ \\
\hline
Total time (h) & $20.23$ & $19.54$ \\
\hline
\end{tabular}
\end{table}

\subsection{Evaluation cost and controller horizons}\label{sec:res_speed}

MFBO evaluated controllers with shorter horizons and lower solver time per control step. Its median step time was $28.0$ times lower than SFBO's over the pooled optimisation evaluations (Table~\ref{tab:steptime}). Each evaluation counts once, with step time defined as its solver time divided by its number of control steps. Supplementary Table~S3 gives the per-replicate results. Shorter simulations made a smaller contribution to evaluation cost, as examined in Section~\ref{sec:res_fidelity}.

\begin{table}[ht]
\centering
\caption{Solver time per control step over the evaluations of all replicates, showing the median and interquartile range (IQR). Each evaluation counts once.}
\label{tab:steptime}
\footnotesize\setlength{\tabcolsep}{3pt}
\begin{tabular}{lrr}
\hline
Evaluations & Median (s) & IQR (s) \\
\hline
SFBO optim. & $1.88$ & $0.895$--$2.81$ \\
MFBO optim. & $0.0672$ & $0.0600$--$0.0785$ \\
Initialisation & $1.15$ & $0.819$--$1.57$ \\
\hline
\end{tabular}
\end{table}

\begin{figure*}[t]
    \centering
    \includegraphics[width=0.75\linewidth]{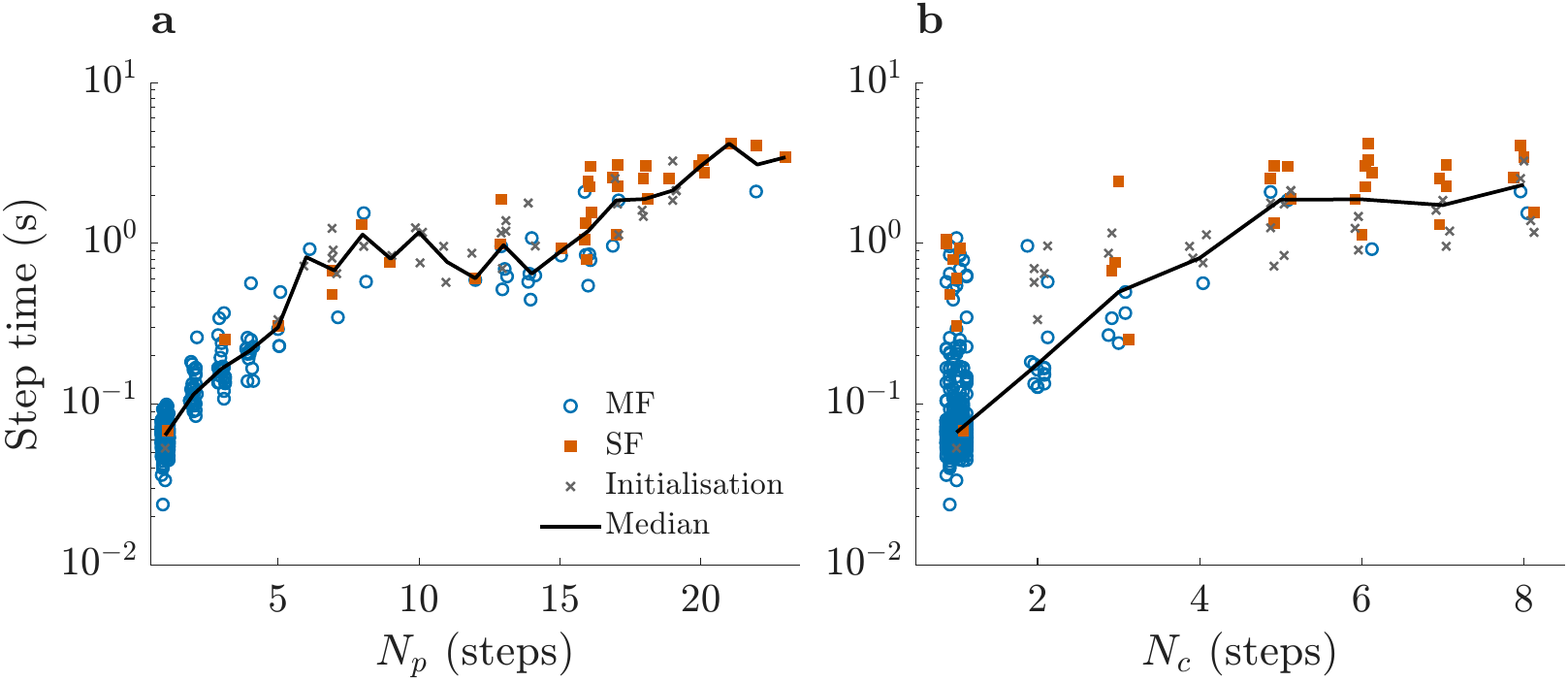}
    \caption{Solver time per control step of every evaluation against the prediction horizon $N_p$ (a) and the control horizon $N_c$ (b), with a small horizontal jitter. Circles denote MFBO, squares SFBO, and crosses shared initialisation evaluations. The black line shows the median per horizon value, with all evaluations pooled.}
\label{fig:steptime_horizon}
\end{figure*}

Figure~\ref{fig:steptime_horizon} shows step time increasing with both the prediction horizon and the control horizon. This pattern depends on the multiple-shooting formulation, SQP solver and test computer. It does not isolate the effects of horizons, controller weights and constraint activity, and the speed ratios need not hold for other solver formulations.

\begin{figure}[!htbp]
    \centering
    \includegraphics[width=\linewidth]{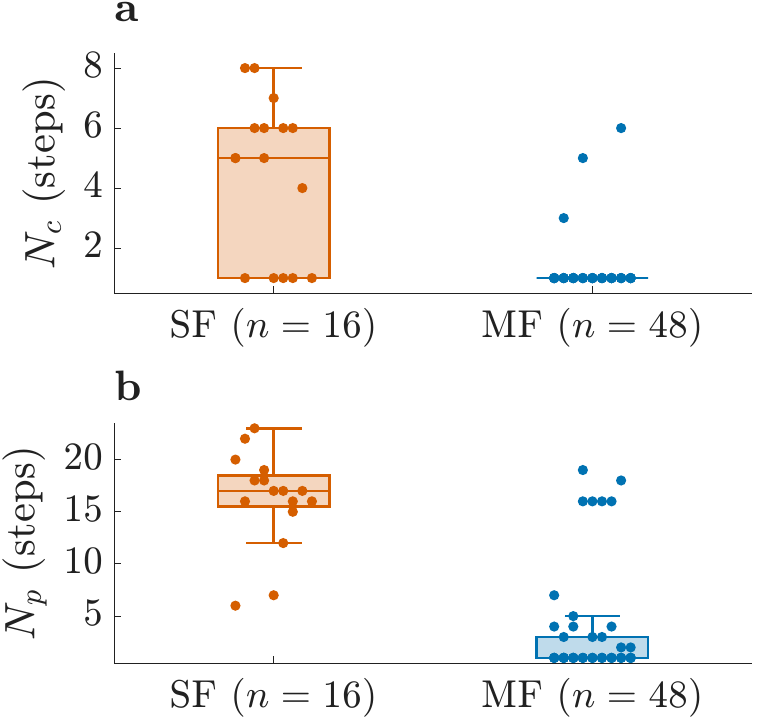}
    \caption{Control horizon $N_c$ (a) and prediction horizon $N_p$ (b) of the union of each method's per-replicate frontier controllers, showing boxes and one marker per controller, with the number of controllers $n$ under each box. No additional dominance filtering is applied across replicates. A shared initialisation-phase controller can appear in both methods' groups.}
\label{fig:horizons}
\end{figure}

The lower evaluation costs also translated into simpler controllers on the retained fronts. The median control and prediction horizons were $N_c=1$ and $N_p=1$ for MFBO, compared with $N_c=5$ and $N_p=17$ for SFBO (Figure~\ref{fig:horizons}). These distributions combine the per-replicate fronts without further dominance filtering.

\begin{figure}[t]
    \centering
    \includegraphics[width=\linewidth]{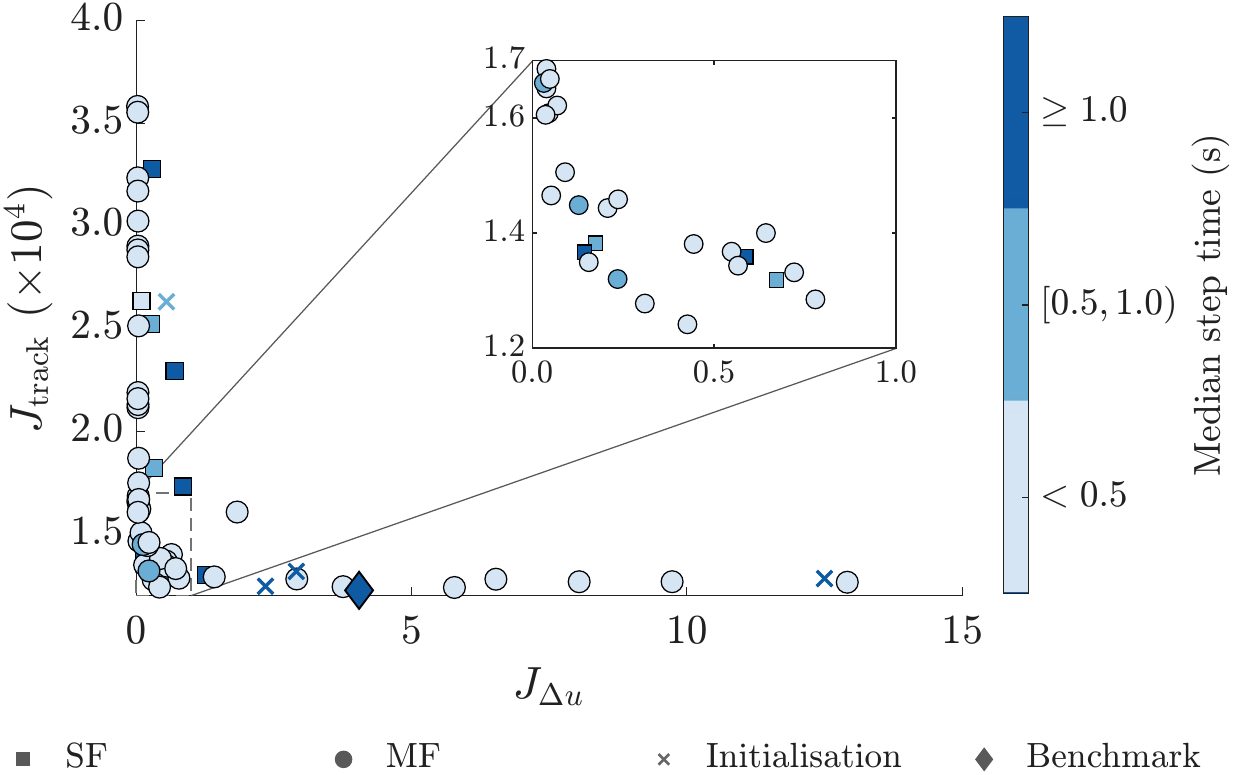}
    \caption{Union of the separate SFBO and MFBO Pareto fronts computed within each replicate, using full-fidelity costs. The main panel shows the benchmark and all frontier controllers except one with $J_{\Delta u}>40$. The inset enlarges the dashed rectangle, $J_{\Delta u}\in[0,1]$ and $J_{\mathrm{track}}\in[1.2,1.7]\times10^4$. Squares denote SFBO optimisation controllers, circles MFBO optimisation controllers, crosses shared initialisation controllers, and the diamond the benchmark. Shared initialisation controllers are shown once, including those on both methods' fronts. The colour bar gives three discrete bands of median computation time per control step, in seconds, with darker shades indicating longer times.}
\label{fig:front_steptime}
\end{figure}

Figure~\ref{fig:front_steptime} shows the tracking--input-variation compromises together with their step times. Slower controllers tended to track better.

MFBO frontier controllers had lower median step times in all six replicates, by factors of $1.57$ to $35.1$. The slowest step of any frontier controller took $18.2$~s, below the $60$~s sampling interval. Faster execution therefore provided additional computational margin, while both methods met the sampling-time requirement on the test computer.

\subsection{Fidelity choice and extrapolation accuracy}\label{sec:res_fidelity}

Full-fidelity verification changed MFBO's final hypervolume only slightly. In every replicate, the hypervolume of the MFBO front at $z = 1$ was within $0.106\%$ of the hypervolume of its estimated front on the objectives, and within $0.767\%$ on the log-objectives.

MFBO favoured high fidelities, with a median of $0.90$ and a $10$--$90\%$ range of $0.80$ to $0.95$. For the $55$ partial-simulation candidates selected from the per-replicate estimated fronts for full-horizon verification, the omitted simulation tails accounted for $13.4\%$ of the full-horizon solver time. The fraction was measured from the partial and complete durations of the same verification reruns, so differences in machine load between separate runs did not enter it.

\begin{figure}[t]
    \centering
    \includegraphics[width=0.78\linewidth]{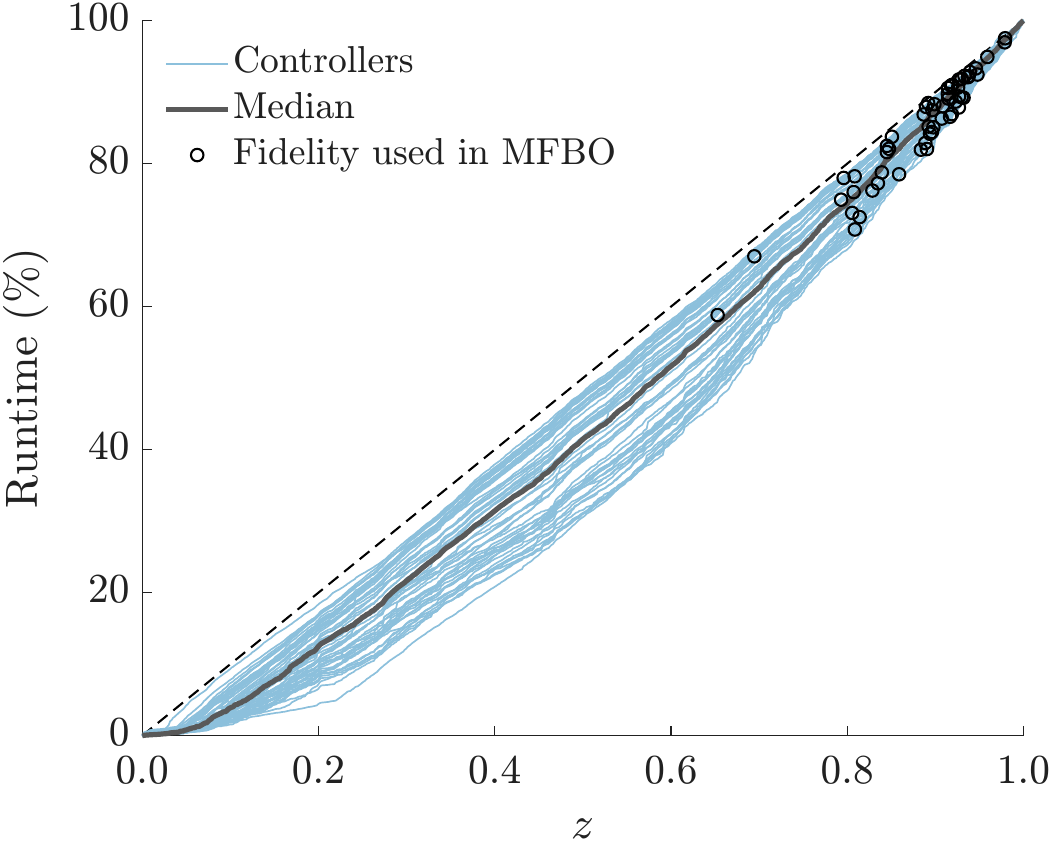}
    \caption{Cumulative solver-time profiles of the $55$ full-horizon verification reruns. For each controller, the solver time accumulated up to fidelity $z$ is expressed as a percentage of its total full-horizon solver time. Light lines show individual profiles, and the dark line shows their pointwise median. Circles mark the fidelities used in the original MFBO evaluations. The dashed line marks equal percentages of solver time and simulated horizon, which a constant step time would give.}
\label{fig:runtime_share}
\end{figure}

Figure~\ref{fig:runtime_share} shows how solver time accumulated over these reruns. The cumulative runtime profiles lay mostly below the proportional-time reference, so later portions of the simulations required more solver time than earlier ones. The omitted fraction of simulated time therefore understated the corresponding fraction of solver time.

To estimate the effect of truncation across all MFBO optimisation-phase evaluations, we interpolated the median runtime profile linearly at the fidelity of each evaluation and used the resulting runtime fraction to estimate its full-horizon solver time. Summed within each replicate, these estimates indicated that evaluating the same candidates at full fidelity would have required $11.4$ to $24.3\%$ more solver time than was recorded. The values are projections for the observed candidate set, based on runtime profiles from the verified subset; no full-fidelity search was run for comparison. Verification costs were excluded from this estimate and exceeded the computation omitted for the verified candidates.

\begin{figure}[t]
    \centering
    \includegraphics[width=0.78\linewidth]{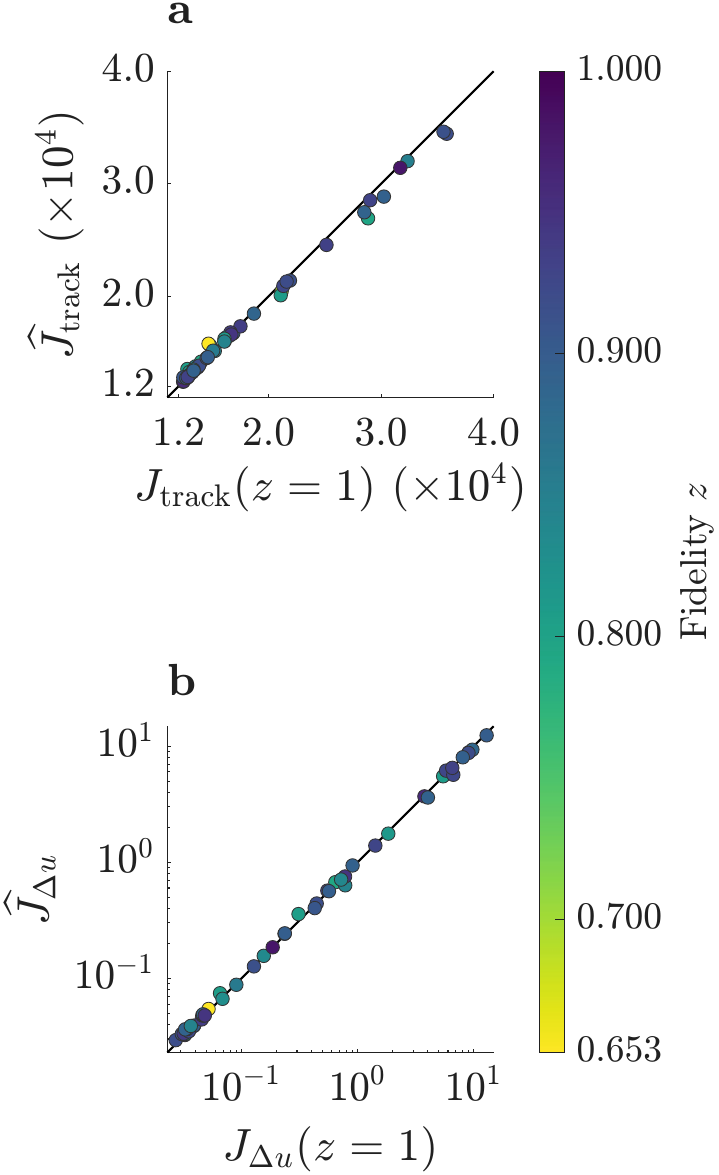}
    \caption{Extrapolated objectives from~\eqref{eq:Jhat} against full-horizon rerun values for the $55$ partial-simulation MFBO candidates selected from the per-replicate estimated Pareto fronts for verification, using the cumulative-cost model in force when each candidate was evaluated. Tracking cost (a) uses linear axes. Input variation (b) uses logarithmic axes. The black line denotes equality. Colour encodes evaluated fidelity, with the scale starting at the lowest value among these candidates. Absolute relative error is $|\widehat J/J(z=1)-1|$.}
\label{fig:surrogate_parity}
\end{figure}

Figure~\ref{fig:surrogate_parity} checks the estimates used during the search against full-horizon rerun values. Median absolute relative errors were $0.815\%$ for tracking and $2.91\%$ for input variation, with largest errors of $7.66\%$ and $19.0\%$. The candidates were selected from estimated fronts, so this checks selected controllers rather than an independent sample of all evaluations. Supplementary Table~S5 compares these errors with those obtained using the final fitted models.

\begin{figure}[t]
    \centering
    \includegraphics[width=0.78\linewidth]{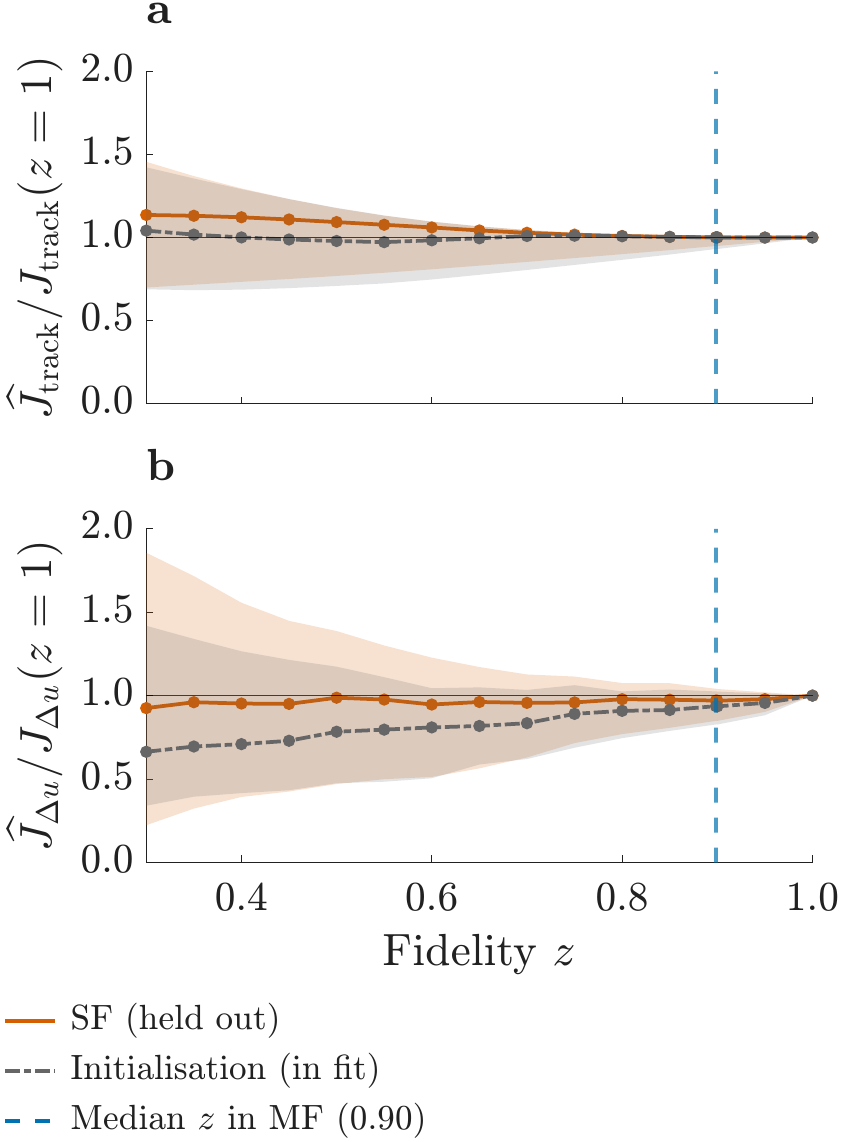}
    \caption{Accuracy of the final cumulative-cost models on complete $z = 1$ evaluations truncated at fidelity $z$, for $J_{\mathrm{track}}$ (a) and $J_{\Delta u}$ (b), showing the median (line) and $5$--$95\%$ range (band) of the ratio of the estimate~\eqref{eq:Jhat} to the full-horizon value. Orange denotes SFBO evaluations, held out from every fit, and grey denotes initialisation-phase evaluations, used in the fit. The dashed line shows the median fidelity of the MFBO evaluations.}
\label{fig:heldout}
\end{figure}

Figure~\ref{fig:heldout} tests the final models on $32$ complete SFBO evaluations that never entered a fit, truncated retrospectively at different fidelities. Estimates were close to the full-horizon values near the median MFBO fidelity, while their spread widened at lower fidelities (Supplementary Table~S6). This check uses different controllers from those selected by MFBO. Together with the direct MFBO reruns, it supports extrapolation in the high-fidelity range favoured by the acquisition function.

Supplementary Figure~S1 shows how the fitted cumulative-cost profiles changed as evaluations were added.

\subsection{Comparison with the benchmark at the tuning setpoint}\label{sec:res_bench}

\begin{figure*}[t]
    \centering
    \includegraphics[width=0.75\linewidth]{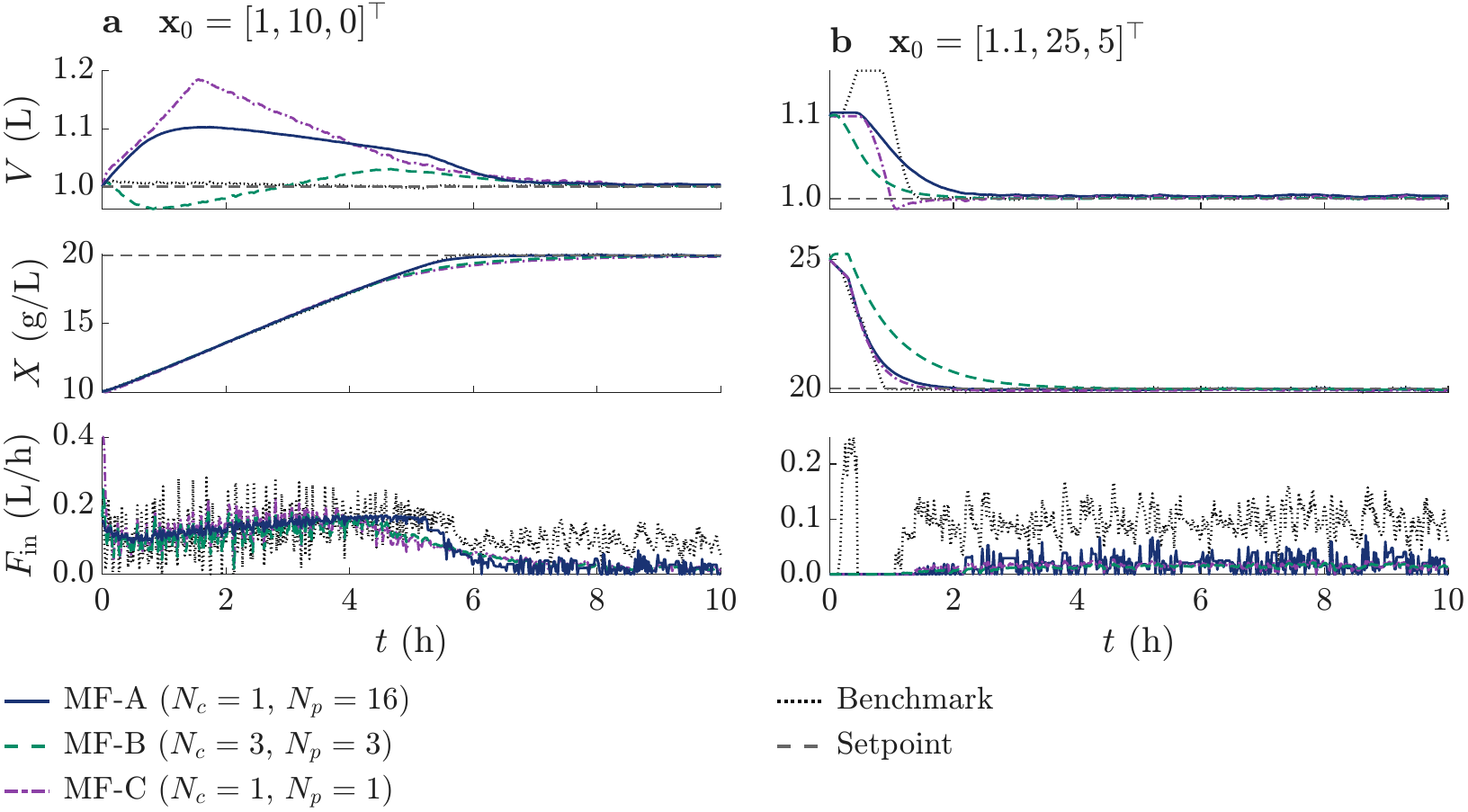}
    \caption{Volume, biomass and inlet flow at $X_{sp} = 20~\mathrm{g\,L^{-1}}$ and $S_{sp} = 5.16\times10^{-4}~\mathrm{g\,L^{-1}}$ for the three MFBO controllers selected from the union of per-replicate tuning fronts in Table~\ref{tab:benchnear} and the benchmark (black dotted). Columns show the two initial-condition scenarios. The complete state and input trajectories are in Supplementary Figure~S2.}
\label{fig:bench_near}
\end{figure*}

Under the optimisation simulation conditions, the benchmark remained the best tracker, with $J_{\mathrm{track}}=12{,}257$. No frontier controller dominated it. The closest tracking costs were $1.14\%$ higher for MFBO and $1.60\%$ higher for SFBO. The latter was a shared initialisation controller. Biomass error dominated the weighted tracking cost, which includes the initial growth transient. Small percentage differences in this total can therefore conceal larger differences elsewhere in the trajectory, as illustrated in Figure~\ref{fig:bench_near}.

Three MFBO controllers combined tracking costs within $5\%$ of the benchmark with at least $5.20$ times lower $J_{\Delta u}$ (Table~\ref{tab:benchnear}). The closest-tracking SFBO-front controller is included for comparison. It belongs to both methods and does not meet the input-variation requirement. The closest smooth MFBO controller, MF-A, had $N_p=16$, showing that useful controllers also included longer horizons. Figure~\ref{fig:bench_near} compares the three MFBO trajectories with the benchmark.

\begin{table}[ht]
\centering
\caption{Full-fidelity comparison under the optimisation simulation conditions of Section~\ref{sec:casestudy}. The three MFBO controllers have $J_{\mathrm{track}}$ within $5\%$ of the benchmark and at most half its $J_{\Delta u}$. The closest-tracking controller on the SFBO fronts is included for comparison. Init. denotes this shared initialisation controller, which belongs to both methods. Gap denotes the relative excess of $J_{\mathrm{track}}$ over the benchmark. Ratio denotes benchmark $J_{\Delta u}$ over controller $J_{\Delta u}$.}
\label{tab:benchnear}
\begin{tabular}{llrrrr}
\hline
Controller & Method & $N_c$ & $N_p$ & Gap (\%) & Ratio \\
\hline
MF-A & MFBO & 1 & 16 & 1.28 & 9.49 \\
MF-B & MFBO & 3 & 3 & 4.23 & 13.1 \\
MF-C & MFBO & 1 & 1 & 4.82 & 5.20 \\\hline
Init. & Both & 6 & 18 & 1.60 & 1.72 \\
\hline
\end{tabular}
\end{table}

\subsection{Transfer to an unseen setpoint schedule}\label{sec:res_schedule}

\begin{figure*}[t]
    \centering
    \includegraphics[width=0.75\linewidth]{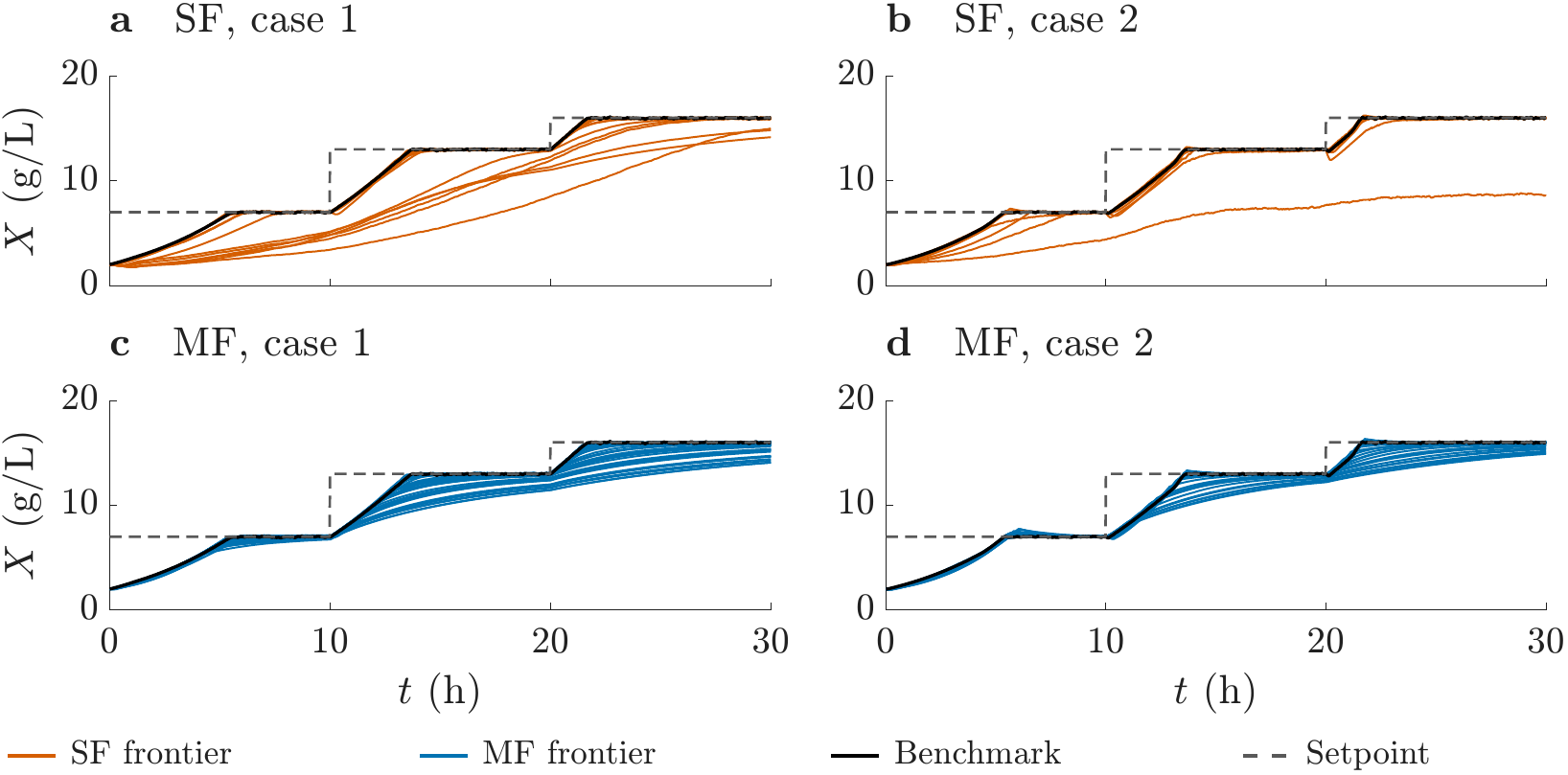}
    \caption{Biomass $X$ on the transferability schedule for the union of the per-replicate tuning frontiers of each method. Rows show SFBO and MFBO, and columns show case~1 (steady-state $S_{sp}$) and case~2 (transient $S_{sp}(X)$). Black lines denote the benchmark, and dashed lines denote the setpoint.}
\label{fig:sched_grid}
\end{figure*}

The unseen schedule tested whether the tuned controllers remained useful away from the optimisation target (Figure~\ref{fig:sched_grid}). In case~1, six of the $16$ SFBO frontier controllers remained outside the $5\%$ biomass band at the end of the first segment, compared with none of the $48$ MFBO controllers. Their largest errors at the final setpoint were nevertheless similar. In case~2, the first-segment count fell to one for SFBO and remained zero for MFBO.

Changing to the transient substrate reference generally reduced end-of-segment biomass errors but did not consistently improve integrated tracking. The median within-controller ratio of case-2 to case-1 $J_X$ was $1.04$ for both methods. Input variation increased for almost all optimisation-phase controllers, with median ratios of $2.05$ for SFBO and $1.45$ for MFBO. Supplementary Table~S7 gives the paired comparisons for both methods, shared initialisation controllers and the benchmark.

\begin{figure*}[t]
    \centering
    \includegraphics[width=0.75\linewidth]{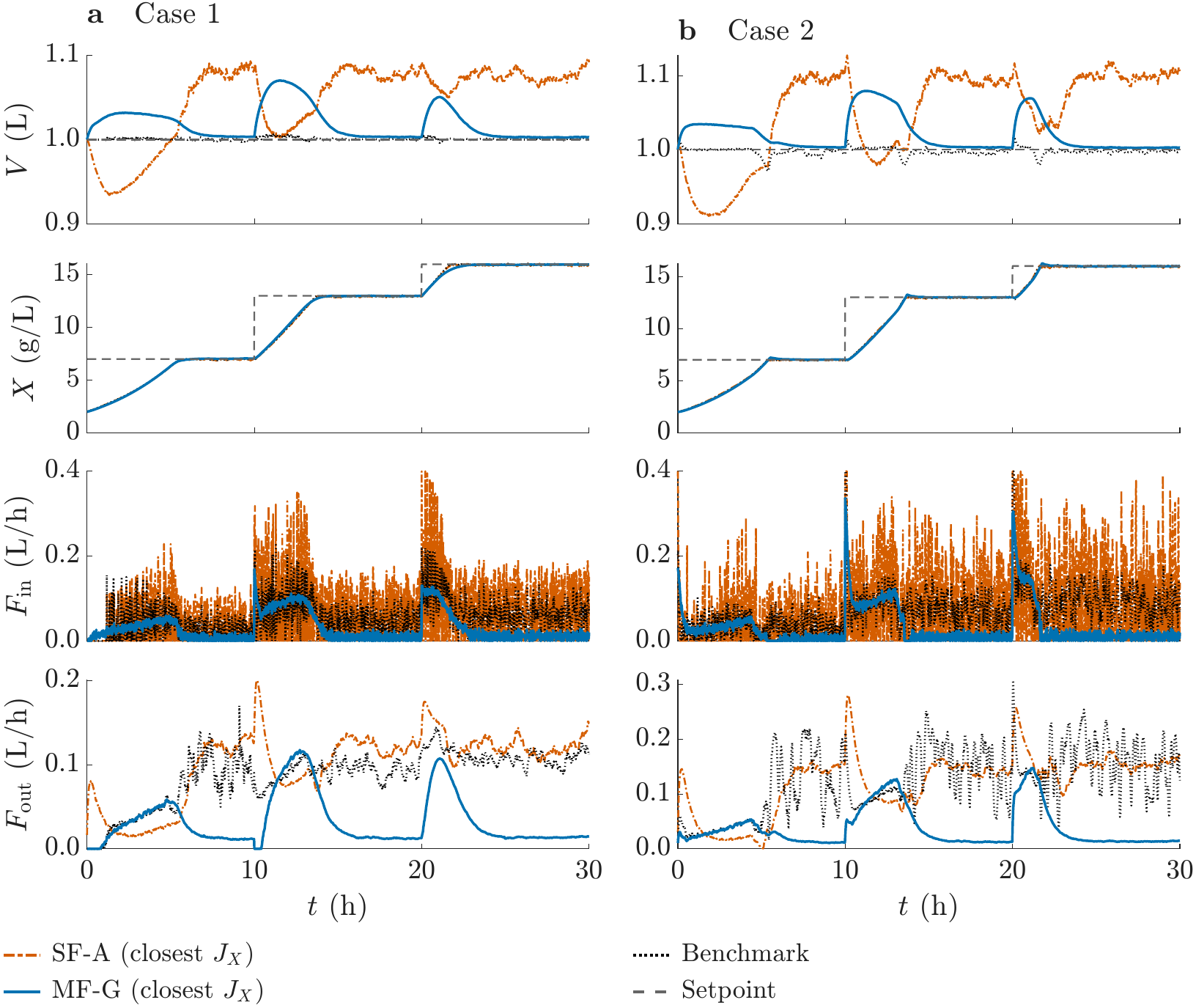}
    \caption{Schedule trajectories of SF-A and MF-G, selected within each method for the closest $J_X$ to the benchmark in case~1, subject to the volume criterion. The same controllers are shown in case~1 (a) and case~2 (b), together with the benchmark, to show the effect of the substrate-reference policy within each controller. Rows show $V$, $X$, $F_{\mathrm{in}}$ and $F_{\mathrm{out}}$. SF curves are vermilion dash-dotted, MF curves are blue solid, the benchmark is black dotted, and the setpoint is grey dashed. Supplementary Figure~S3 shows all selected schedule trajectories.}
\label{fig:sched_dom}
\end{figure*}

Figure~\ref{fig:sched_dom} compares the closest-tracking SFBO and MFBO controllers selected in case~1 under both substrate policies. Five MFBO optimisation-phase controllers dominated the benchmark in case~1 (Table~\ref{tab:scheddom}), compared with none from SFBO. In case~2, no optimisation-phase controller of either method dominated it. One shared initialisation controller dominated the benchmark in both cases, but its volume fell below $0.9$~L, so it is excluded from Table~\ref{tab:scheddom} and Supplementary Figure~S3. Transfer of the tuning results therefore depended on the substrate-reference policy.

\begin{table}[ht]
\centering
\caption{Unseen setpoint schedule under case~1, using the steady-state substrate reference. MFBO controllers that dominate the benchmark on $(J_X, J_{\Delta u})$, ordered by increasing $J_{\Delta u}$. Supplementary Table~S8 identifies the controllers. Gap denotes the relative difference of $J_X$ from the benchmark. Ratio denotes benchmark $J_{\Delta u}$ over controller $J_{\Delta u}$. Step time denotes the median over the simulation.}
\label{tab:scheddom}
\begin{tabular}{lrrr}
\hline
Controller & Gap (\%) & Ratio & Step time (s) \\
\hline
MF-F & $-2.16$ & $21.9$ & $0.447$ \\
MF-A & $-1.47$ & $8.42$ & $0.211$ \\
MF-E & $-0.828$ & $2.99$ & $0.0377$ \\
MF-C & $-0.401$ & $2.78$ & $0.0320$ \\
MF-D & $-2.13$ & $1.08$ & $0.0333$ \\
Benchmark & $0$ & $1$ & $4.67$ \\
\hline
\end{tabular}
\end{table}

Across all frontier controllers, MFBO's median step time was about $20$ to $24$ times lower than SFBO's in the two schedule cases. Supplementary Table~S9 gives both methods' step times for every replicate and the pooled sets, together with the benchmark. Using a reference point fixed across both cases and methods, MFBO also had larger log-objective hypervolume in all six replicates in each case.

\clearpage
\twocolumn

\section{Discussion}\label{sec:discussion}

\subsection{Computational efficiency and search performance}

The main benefit of MFBO came from spending the tuning budget on more candidates. Runtime weighting steered the search towards controllers that are cheap to simulate, and fidelity selection shortened the simulations that remained. Together they let MFBO complete a median of 26.0 evaluations per solver hour, compared with 1.30 for SFBO. Because MFBO also attained larger full-fidelity hypervolume in all six paired replicates, the additional evaluations did not come at the expense of front quality, so they translated into a wider choice of verified tracking--smoothness compromises.

The median MFBO/SFBO hypervolume ratios were 1.01 in objective space and 1.36 in log-objective space. The objective-space ratio is small because the reference point sits at the largest observed values, while the Pareto fronts lie orders of magnitude lower. Both methods then share a very large dominated region, and the curvature of the front is poorly represented, thus the log-objective ratio shows the relative differences more clearly in the region of interest. For controller selection, the relevant question is whether the additional exploration produced useful alternatives near the desired tracking performance. The benchmark comparison indicates that it did. Three MFBO controllers had tracking costs only 1.28 to 4.82

The largest reduction in evaluation cost was associated with the controller tunings themselves. Across optimisation-phase evaluations, MFBO's median step time was $28.0$ times lower than SFBO's. Runtime weighting favours inexpensive candidates, allowing more of the budget to be spent on exploration rather than on computationally demanding prediction horizons with limited additional benefit. Importantly, this preference did not prevent MFBO from finding useful longer-horizon controllers when they improved tracking. The resulting full-fidelity hypervolume remained larger despite the lower execution costs. The hypervolume trajectories in Figure~\ref{fig:hv_time} show that the advantage emerged at different stages across replicates, with early improvements in some runs and a lead in every replicate by 2 h.

The long settling time of the process may have limited the extent to which simulations could be truncated while retaining sufficient information to distinguish controllers, consistent with the generally high selected fidelities and their median of $z = 0.90$. Nevertheless, truncation reduced evaluation costs, with the omitted tails accounting for $13.4\%$ of full-horizon solver time among the estimated Pareto controllers selected for verification. Later simulation periods were more computationally expensive, so the solver-time savings exceeded the proportion of simulation time omitted. Applying the observed median runtime profile to all MFBO optimisation-phase evaluations indicated that evaluating the same candidates at full fidelity would have required $11.4$ to $24.3\%$ more solver time per replicate. At each replicate's mean evaluation cost, the avoided computation was equivalent to earning approximately $1.6$ to $36$ more evaluations. Although these projections quantify the potential contribution of truncation for the observed candidate sets, they do not establish how many candidates a full-fidelity runtime-aware search would have evaluated.

Despite the long transients, partial trajectories still supported accurate full-horizon objective estimates over the fidelity range used during optimisation, with median absolute relative errors of $0.82\%$ for tracking and $2.91\%$ for input variation, while full-fidelity verification changed the resulting hypervolume only slightly. Greater computational savings may be achievable in problems dominated by steady-state operation or more predictable tail costs, where a larger proportion of each simulation could be omitted without compromising the information needed to distinguish controllers. Conversely, the acquisition function permits full-fidelity evaluations when these are more informative, allowing the workflow to adapt simulation length during tuning rather than requiring a fixed truncation horizon before the relevant closed-loop settling behaviour is known.

Full-fidelity verification does not cancel these savings. Full-fidelity evaluations are expensive, and in a control application there is little reason to verify controllers that track worse than the knee of the front. Resuming each simulation from its saved end state needs only the remaining horizon. Under this accounting, MFBO's solver time including verification ranged from 15.49

\subsection{Controller choice and transfer to unseen operating conditions}

The benchmark comparison illustrates why retaining several controllers can be more useful than seeking a single best tuning. Multi-objective optimisation leaves the final balance between tracking and input activity to the application, and a well-populated front provides more alternatives from which to choose. The 61-step benchmark remained the best tracker on the tuning problem, but MFBO found several controllers with only slightly higher tracking costs and substantially lower input variation. For example, MF-A achieved $9.49$-fold lower $J_{\Delta u}$ at the cost of $1.28\%$ higher $J_{\mathrm{track}}$. MFBO also found a controller within $5\%$ of the benchmark tracking cost in every replicate, compared with two replicates for SFBO. Within the tested budget, MFBO therefore improved both the range of available compromises and the consistency with which tight tracking requirements could be met.

The transfer tests extend this comparison beyond the tuning conditions, since neither method was tuned on either unseen schedule case. In case~1, which used steady-state substrate references at the new biomass targets, five optimisation-phase MFBO controllers dominated the benchmark in both integrated biomass error and input variation. Neither the tuned controllers nor the benchmark had been designed for this combination of targets and reference policy. The controllers identified during tuning thus remained useful when both the operating targets and the reference policy differed from those used to obtain them.

Case~2 used the transient substrate-reference policy under which the benchmark had been deployed \citep{Carmel2026JProCont}. No optimisation-phase controller dominated the benchmark in this case. Nevertheless, the closest-tracking MFBO controller, MF-H, achieved a biomass tracking cost only $0.401\%$ higher than the benchmark's with $32.4$-fold lower $J_{\Delta u}$. A controller tuned without the deployment schedule therefore retained a favourable tracking--smoothness compromise against a controller designed for that reference policy. The closest-tracking SFBO controller, SF-B, offered a similar compromise, with a tracking cost $0.591\%$ higher and $11.4$-fold lower $J_{\Delta u}$. Across both schedule cases, MFBO retained larger log-objective hypervolume in every replicate and median step times approximately $20$ to $24$ times lower than SFBO's.

The transfer responses also show why a broader controller set matters for engineering selection. In both cases, the closest-tracking SFBO controller, SF-A, did not return the volume to its setpoint by the end of the run (Figure~\ref{fig:sched_dom}). Favourable biomass tracking therefore coexisted with an undesirable response elsewhere in the system. A sparsely populated front provides fewer alternatives when such behaviour becomes apparent. In practice, controller acceptance may depend on settling behaviour, volume excursions, actuator activity and computational margin, some of which may be difficult to express adequately as objectives or constraints before tuning. The broader selection returned by MFBO allows these considerations to inform the final choice after the closed-loop responses have been examined.

\subsection{Short-horizon control and implications for fermentation}

The frequent selection of one-step prediction horizons indicates that a relatively simple feedback structure was sufficient for many useful controllers in this case study. With $N_p = N_c = 1$ and $\mathbf{R}_u = 0$, the only decision variable is the applied input $\mathbf{u}_k$, and the only predicted state is $\mathbf{x}_{k+1} = f(\mathbf{x}_k,\mathbf{u}_k)$. The state-tracking term in~\eqref{eq:nmpc_cost} is fixed by the measured state, so $\mathbf{u}_k$ minimises the input-increment cost $\|\mathbf{u}_k-\mathbf{u}_{k-1}\|^2_{\mathbf{R}_{\Delta u}}$ plus the terminal cost at $\mathbf{x}_{k+1}$ and $\mathbf{u}_k$. The terminal matrix $\mathbf{P}$ evaluates the NMPC weights along the LQR closed loop~\eqref{eq:Plyap}--\eqref{eq:Qbar}, so the terminal cost approximates the cost of continuing under LQR feedback from $\mathbf{x}_{k+1}$. The controller therefore performs a one-step lookahead on the LQR policy: it optimises the first move under the NMPC weights, predicts its effect with the nonlinear model, enforces the input and state constraints, and represents all later moves by the LQR law. The state weights $\mathbf{Q}$ enter this choice only through $\mathbf{P}$, whereas $\mathbf{R}_{\Delta u}$ enters both directly, on the first move, and through $\mathbf{P}$, on the moves of the LQR law. Its competitive performance shows that extended online nonlinear prediction was unnecessary for much of the useful part of the front. It does not, by itself, demonstrate that the terminal approximation accurately represents the longer-term nonlinear response.

The Monod kinetics provide a process-level explanation for this behaviour. When the substrate concentration is high relative to the half-saturation constant, growth approaches its maximum rate and becomes relatively insensitive to additional substrate. As substrate is depleted, the growth rate falls towards zero. With the small half-saturation constant used here, much of the control task consists of maintaining substrate availability during biomass accumulation and reducing it as the target is approached, while coordinating dilution. Once growth is close to the process limit, longer prediction has limited scope to accelerate biomass accumulation. Its additional value lies mainly in shaping the approach to the target, managing constraints and balancing actuator activity. The advantage of longer prediction non-linear predictions in bioprocess would appear when handling complex non-linear disturbances or tight constraint.

The transient substrate-reference policy makes part of this strategy explicit. By prescribing substrate availability according to the biomass deficit, the supervisory layer supplies a growth-to-regulation policy that need not be discovered through long-horizon optimisation alone. The experimental reference study used this layer to promote substrate availability during growth and restrict feeding near the biomass target \citep{Carmel2026JProCont}. The feedback complexity required for satisfactory control therefore depends not only on the nonlinear growth law, but also on how the reference policy structures the task.

These results motivate a direct comparison with saturated LQR control. The one-step NMPC controllers are not equivalent to saturated linear feedback: nonlinear prediction remains in the optimisation, and their tuned weights generally differ from the LQR design weights. Their performance nevertheless makes simpler feedback a credible alternative for this operating regime. Longer prediction also retained value for tighter tracking, as illustrated by MF-A, the closest smooth MFBO alternative to the benchmark, with $N_p = 16$. The implication is not that long horizons are unnecessary, but that their computational cost should be justified by the performance they add. The observed horizon preferences and timing ratios remain specific to the implemented NLP formulation, terminal cost, search bounds and hardware.

\subsection{Application and further development}

The proposed workflow separates broad exploration from final controller acceptance. Partial simulations and runtime-aware acquisition allow more candidates to be considered during tuning, after which full-fidelity evaluation can focus on controllers that meet the intended tracking, smoothness and execution-time requirements. Where continuation is supported, saved simulation states allow completed computation to be reused. Low controller execution costs also make repeated validation less expensive, extending the value of inexpensive structures beyond the tuning phase.

For a new application, the cumulative-cost model should be assessed using retrospectively truncated complete trajectories and full-fidelity completion of selected candidates. These checks should examine the estimates available during the search, not only those produced by the final fitted model. Delayed disturbances, late penalties and persistent transients may require higher fidelities, whereas predictable tails may permit greater truncation. The objective GP does not explicitly propagate uncertainty from the cumulative-cost extrapolation, making these checks particularly important. Initialisation, optimisation overhead and verification should also receive explicit computational allocations, since overhead becomes more consequential as closed-loop evaluations become cheaper.

The present comparison establishes the benefit of the combined workflow relative to budget-limited SFBO, which completed $3$ to $11$ optimisation-phase evaluations per replicate. It does not establish superiority over random or space-filling search, fixed short-horizon tuning or saturated LQR control, none of which was tested. Comparisons with these alternatives, together with ablations of runtime weighting and fidelity selection, would help identify where the workflow offers the greatest benefit. Within the tested setting, its practical contribution is clear: MFBO used the tuning budget to produce more competitive controller choices, achieved larger full-fidelity hypervolume in every paired replicate, and favoured controllers that executed faster. The benefit is therefore not simply cheaper simulation, but a broader and computationally less demanding basis for controller selection and subsequent validation.

\section{Conclusions}

To the best of our knowledge, this is the first application of multi-objective multi-fidelity Bayesian optimisation to controller tuning. On the NMPC bioreactor problem, the results demonstrate its practical value compared with single-fidelity BO, by exploring more controllers with less computation per evaluation, obtaining a better full-fidelity hypervolume, and favouring simpler controllers that executed faster. At the nominal 3 h optimisation-phase solver-time budget, MFBO completed a median of 26.0 evaluations per solver hour, compared with 1.30 for SFBO, and attained larger full-fidelity hypervolume in all six paired replicates. The benefit was therefore not simply a larger number of evaluations, but a wider choice of verified tracking--smoothness compromises within the available computational budget.

Although slower controllers can often offer better tracking, the combination of competitive objective trade-offs and lower computation cost makes the MFBO solutions practically attractive. Faster execution provides computational margin and can make repeated closed-loop validation with stochastic plant models more affordable. In applications seeking one or a few controllers, full-horizon verification can focus on a selected shortlist, with further candidates checked as needed. This can reduce the verification workload relative to the broader front assessment used in this study. The cost of this post-selection strategy remains to be evaluated.

The findings support the MFBO workflow for simulation-based tuning when closed-loop evaluations are expensive, partial trajectories support useful full-horizon estimates, and inexpensive controller structures retain acceptable performance. The experiments assessed the combined MFBO workflow under a nominal plant and one shared noise realisation. Tests across plant uncertainty, solvers and computation budgets would clarify the range of effective application. For new applications, checks of extrapolation accuracy and full-fidelity validation of selected controllers provide a practical route from efficient tuning to assessment under the intended operating conditions.

\section*{Declarations}

\noindent\textbf{CRediT authorship contribution statement.} \textbf{Lipe Carmel.} Conceptualization, Methodology, Software, Validation, Formal analysis, Investigation, Data curation, Visualization, Writing -- original draft. \textbf{Patrick Souza Lima.} Methodology, Software, Writing -- review \& editing. \textbf{Idelfonso Bessa dos Reis Nogueira.} Supervision, Writing -- review \& editing. \textbf{Nadav Bar.} Conceptualization, Supervision, Project administration, Funding acquisition, Resources, Writing -- review \& editing.

\noindent\textbf{Declaration of competing interest.} The authors declare that they have no known competing financial interests or personal relationships that could have appeared to influence the work reported in this paper.

\noindent\textbf{Funding.} This research was funded by the European Union's Horizon Europe programme under the iCulture project (Grant Agreement No.~101082010).

\noindent\textbf{Data availability.} The code used in this study will be made available in the GitHub organisation of the Microbial Feedback Control Laboratory (\url{https://github.com/Microbial-Feedback-Control-Laboratory}). The data are available from the corresponding author on reasonable request.

\noindent\textbf{Declaration of generative AI and AI-assisted technologies in the manuscript preparation process.} During the preparation of this work the authors used Anthropic's Claude and OpenAI's ChatGPT in order to improve readability and language. After using these services, the authors reviewed and edited the content as needed and take full responsibility for the content of the publication.

\section*{Acknowledgements}
We thank all members of the iCulture project consortium for their collaboration and support throughout this study.

\appendix

\section{Design of the LQR weights}\label{app:lqr}

For each candidate weight set, the gain $\mathbf{K}$ was synthesised from the plant linearised at the midpoint of the biomass operating region, $(V, X, S) = (1~\mathrm{L},\ 10~\mathrm{g\,L^{-1}},\ 2.41\times10^{-4}~\mathrm{g\,L^{-1}})$, and the resulting closed loop was simulated on the full nonlinear model over a $20$~h horizon at the design sampling interval $T_s = 1$~min, tracking the target $(V_{sp}, X_{sp}, S_{sp}) = (1~\mathrm{L},\ 15~\mathrm{g\,L^{-1}},\ 3.29\times10^{-4}~\mathrm{g\,L^{-1}})$ from two initial conditions that each place a defined regulatory demand on the design. The first, $(V, X, S) = (1.1~\mathrm{L},\ 5~\mathrm{g\,L^{-1}},\ 1~\mathrm{g\,L^{-1}})$, starts above the volume target, so recovering $V_{sp}$ calls for net outflow rather than the inflow-only compensation that a $V(0) = V_{sp}$ start would allow, and the weights are thereby tuned to use the outflow more actively. The second starts at the target with biomass raised to $17~\mathrm{g\,L^{-1}}$. Removing this overshoot requires the feed to increase and dilute the culture, which keeps the magnitude weight $\mathbf{R}_{u,\mathrm{LQR}}$ on the feed input bounded, since conditions that approached the target from below alone would hold that input near its steady value and leave its weight unconstrained.

It is still possible for optimal controllers to exploit the model structure to control the system through unintended mechanisms, such as controlling the biomass through the substrate alone, which could lead to unnecessarily low or high weights. We therefore include a regularisation ridge term weighting $\lVert \boldsymbol{\theta}_{\mathrm{LQR}} \rVert^{2}$ to hold the design near unit magnitude, favouring solutions with balanced weights across states and inputs.

The design weights were obtained by minimising a scalarised cost aggregated over the two initial conditions,
\begin{equation}
\begin{split}
\boldsymbol{\theta}_{\mathrm{LQR}}^{\star} = \arg\min_{\boldsymbol{\theta}_{\mathrm{LQR}}}\;
&\frac{1}{2}\sum_{c=1}^{2}\Big( J_{\mathrm{track}}^{(c)}(\boldsymbol{\theta}_{\mathrm{LQR}}) + 10^{4}\, J_{\Delta u}^{(c)}(\boldsymbol{\theta}_{\mathrm{LQR}}) \Big) \\
&+ 10^{2}\,\lVert \boldsymbol{\theta}_{\mathrm{LQR}}\rVert^{2},
\end{split}
\label{eq:lqr_tuning}
\end{equation}
with the per-scenario tracking and control-variation terms
\begin{align}
J_{\mathrm{track}}^{(c)}(\boldsymbol{\theta}_{\mathrm{LQR}}) &=
\sum_{k=0}^{1199}\left\| \left(\mathbf{x}_{k}^{(c)}-\mathbf{x}_{sp}\right)\odot[10,\ 1,\ 1]\right\|_2^2, \label{eq:lqr_track}\\
J_{\Delta u}^{(c)}(\boldsymbol{\theta}_{\mathrm{LQR}}) &=
\sum_{k=1}^{1199}\left\|\mathbf{u}_{k}^{(c)}-\mathbf{u}_{k-1}^{(c)}\right\|_2^2, \label{eq:lqr_tv}
\end{align}
where $c$ indexes the two initial conditions, and $\mathbf{x}_{k}^{(c)}$ and $\mathbf{u}_{k}^{(c)}$ are the closed-loop state and input at step $k$ of the corresponding nonlinear simulation. The volume residual uses the same fixed factor-ten scaling as the BO tracking objective~\eqref{eq:Jtrack_part}, explained in Section~\ref{sec:mfeval}. The factor $10^{4}$ on $J_{\Delta u}$ is a fixed design choice intended to balance the terms of the LQR tuning criterion. The ridge term weighting $\lVert \boldsymbol{\theta}_{\mathrm{LQR}}\rVert^{2}$ by $10^{2}$ discourages extreme logarithmic weights. It does not impose bounds on the search. The criterion was minimised by a quasi-Newton (BFGS) method from a unit-weight starting point.

The implemented design vector $\boldsymbol{\theta}_{\mathrm{LQR}}$ gives the weights
\begin{align*}
Q_{\mathrm{LQR},22} &= 1.005\times10^{-2},\quad Q_{\mathrm{LQR},33} = 1.001,\\
\mathbf{R}_{u,\mathrm{LQR}} &= \mathrm{diag}(3.054\times10^{1},\ 3.363,\ 1.061\times10^{-1}),\\
\mathbf{R}_{\Delta u,\mathrm{LQR}} &= \mathrm{diag}(1.103,\ 1.281,\ 7.630\times10^{-1}).
\end{align*}
These fixed design weights were used to synthesise the LQR gain for the tuning runs. At the tuning target $(V_{sp}, X_{sp}) = (1~\mathrm{L},\ 20~\mathrm{g\,L^{-1}})$, the steady state with $F_{\mathrm{m}} = 0$ and $F_{\mathrm{in}} = F_{\mathrm{out}}$ (Section~\ref{sec:terminal}) is $\mathbf{x}_{sp} = [1~\mathrm{L},\ 20~\mathrm{g\,L^{-1}},\ 5.16\times 10^{-4}~\mathrm{g\,L^{-1}}]^\top$ with $\mathbf{u}_{sp} = [0.0127,\ 0,\ 0.0127]^\top~\mathrm{L\,h^{-1}}$.

\bibliographystyle{elsarticle-harv}
\bibliography{example}

\end{document}


\section*{Supplementary Material}

\section*{Derivation of the cumulative-cost fit}

\label{sec:Sphi}

The fit is performed separately for each objective $i$. Throughout this derivation, $\phi_i(z)=I_z(a_i,b_i)$ denotes the cumulative fraction model; its parameter dependence is implicit. Evaluation $j=1,\dots,M$ supplies retained samples $k=1,\dots,n_j$ at fidelities $z_{jk}=t_{jk}/T$, where $T$ is the full simulation horizon. The observed cumulative cost $J^{\mathrm{part}}_{i,j}(z_{jk})$ includes the contributions from both initial-condition scenarios. Define
\begin{equation}
g_{jk}=\log J^{\mathrm{part}}_{i,j}(z_{jk}),
\qquad N=\sum_{j=1}^{M}n_j.
\label{eq:Sphi_data}
\end{equation}
Both $z_{jk}$ and $g_{jk}$ are data. The fit retains samples with $z_{jk}\geq0.1$ and finite $g_{jk}$, and uses evaluations with at least two retained samples. Excluding early samples does not remove their cost contributions from the subsequent cumulative sums.

The model approximates the cumulative cost by a full-horizon scale multiplied by the accumulated fraction:
\begin{equation}
J^{\mathrm{part}}_{i,j}(z_{jk})\approx e^{c_j}\phi_i(z_{jk}).
\label{eq:Sphi_model}
\end{equation}
Here $c_j$ is a free log-scale parameter for evaluation $j$, whereas $(a_i,b_i)$ are shared by all evaluations. Since $\phi_i(1)=1$, $e^{c_j}$ represents the modelled full-horizon total. The fit treats $c_j$ as free even for full-horizon evaluations whose observed totals are known. Taking logarithms of both sides of~\eqref{eq:Sphi_model} gives
\begin{equation}
\begin{aligned}
\log J^{\mathrm{part}}_{i,j}(z_{jk})
&\approx \log\!\left(e^{c_j}\phi_i(z_{jk})\right)\\
&=\log e^{c_j}+\log\phi_i(z_{jk})\\
&=c_j+\log\phi_i(z_{jk}).
\end{aligned}
\label{eq:Sphi_log}
\end{equation}
Using~\eqref{eq:Sphi_data}, the observed log-cost minus its model prediction is therefore $g_{jk}-c_j-\log\phi_i(z_{jk})$. Squaring and averaging these differences gives the joint fitting objective
\begin{equation}
\begin{aligned}
J(a_i,b_i,c_1,\dots,c_M)
&=\frac{1}{N}\sum_{j=1}^{M}\sum_{k=1}^{n_j}
\left[g_{jk}-c_j-\log\phi_i(z_{jk})\right]^2\\
&\quad+\lambda\left[(a_i-1)^2+(b_i-1)^2\right].
\end{aligned}
\label{eq:Sphi_joint}
\end{equation}
For fixed $(a_i,b_i)$, only the squared differences of evaluation $j$ depend on $c_j$. Differentiating~\eqref{eq:Sphi_joint} with respect to $c_j$ gives
\begin{equation}
\begin{aligned}
\frac{\partial J}{\partial c_j}
&=\frac{1}{N}\sum_{k=1}^{n_j}
2\left[g_{jk}-c_j-\log\phi_i(z_{jk})\right](-1)\\
&=-\frac{2}{N}\sum_{k=1}^{n_j}
\left[g_{jk}-c_j-\log\phi_i(z_{jk})\right].
\end{aligned}
\label{eq:Sphi_derivative}
\end{equation}
Set this derivative to zero, divide by $-2/N$, and expand the sum:
\begin{equation}
\begin{aligned}
0&=-\frac{2}{N}\sum_{k=1}^{n_j}
\left[g_{jk}-c_j-\log\phi_i(z_{jk})\right],\\
0&=\sum_{k=1}^{n_j}
\left[g_{jk}-c_j-\log\phi_i(z_{jk})\right],\\
0&=\sum_{k=1}^{n_j}g_{jk}-n_jc_j
-\sum_{k=1}^{n_j}\log\phi_i(z_{jk}).
\end{aligned}
\label{eq:Sphi_stationary}
\end{equation}
Rearranging and dividing by $n_j$ gives
\begin{equation}
\begin{aligned}
n_j\widehat c_j
&=\sum_{k=1}^{n_j}g_{jk}-\sum_{k=1}^{n_j}\log\phi_i(z_{jk}),\\
\widehat c_j
&=\frac{1}{n_j}\sum_{k=1}^{n_j}g_{jk}
-\frac{1}{n_j}\sum_{k=1}^{n_j}\log\phi_i(z_{jk}).
\end{aligned}
\label{eq:Sphi_offset}
\end{equation}
This stationary point is the unique minimum with respect to $c_j$, because
\begin{equation}
\frac{\partial^2 J}{\partial c_j^2}=\frac{2n_j}{N}>0.
\label{eq:Sphi_second_derivative}
\end{equation}

Using the notation of the main text,
\begin{equation}
v_j(z)=\log J^{\mathrm{part}}_{i,j}(z)-\log\phi_i(z),
\qquad
\widehat c_j=\frac{1}{n_j}\sum_{\ell=1}^{n_j}v_j(z_{j\ell}).
\label{eq:Sphi_v}
\end{equation}
Substituting this offset into each difference in~\eqref{eq:Sphi_joint} gives
\begin{equation}
\begin{aligned}
g_{jk}-\widehat c_j-\log\phi_i(z_{jk})
&=g_{jk}-\log\phi_i(z_{jk})
-\frac{1}{n_j}\sum_{\ell=1}^{n_j}v_j(z_{j\ell})\\
&=v_j(z_{jk})-\frac{1}{n_j}\sum_{\ell=1}^{n_j}v_j(z_{j\ell}).
\end{aligned}
\label{eq:Sphi_substitution}
\end{equation}
Thus the profile cost is the joint objective with all offsets replaced by their least-squares values:
\begin{equation}
\begin{aligned}
L(a_i,b_i)&=J(a_i,b_i,\widehat c_1,\dots,\widehat c_M)\\
&=\frac{1}{N}\sum_{j=1}^{M}\sum_{k=1}^{n_j}
\left[v_j(z_{jk})-\frac{1}{n_j}\sum_{\ell=1}^{n_j}v_j(z_{j\ell})\right]^2\\
&\quad+\lambda\left[(a_i-1)^2+(b_i-1)^2\right].
\end{aligned}
\label{eq:Sphi_profile}
\end{equation}
The offsets $c_1,\dots,c_M$ have now been eliminated analytically. Thus $L(a_i,b_i)$ depends on only two parameters, $(a_i,b_i)$, rather than the $M+2$ parameters of the joint cost $J(a_i,b_i,c_1,\dots,c_M)$. No numerical optimisation of the offsets is required.

To separate the data from the model explicitly, expand the difference inside~\eqref{eq:Sphi_profile}:
\begin{equation}
\begin{aligned}
v_j(z_{jk})-\frac{1}{n_j}\sum_{\ell=1}^{n_j}v_j(z_{j\ell})
&=g_{jk}-\log\phi_i(z_{jk})
-\frac{1}{n_j}\sum_{\ell=1}^{n_j}
\left[g_{j\ell}-\log\phi_i(z_{j\ell})\right]\\
&=\left[g_{jk}-\frac{1}{n_j}\sum_{\ell=1}^{n_j}g_{j\ell}\right]
-\left[\log\phi_i(z_{jk})-\frac{1}{n_j}\sum_{\ell=1}^{n_j}\log\phi_i(z_{j\ell})\right].
\end{aligned}
\label{eq:Sphi_centred}
\end{equation}
The first bracket contains the observed log-cost minus its evaluation mean. The second contains the model log-fraction minus its evaluation mean. The loss therefore fits the shape of each log-cost trajectory after removing its level. Multiplying all costs of one evaluation by a positive constant adds the same constant to all its log-costs, which cancels in~\eqref{eq:Sphi_centred}. Cost scale does not change that evaluation's contribution. However, each retained sample has equal weight, so an evaluation's weight is proportional to $n_j$.

The penalty in~\eqref{eq:Sphi_profile} favours $a_i=b_i=1$, for which $\phi_i(z)=z$ and cost accumulates at a constant average rate. Its strength is selected by cross-validation over whole evaluations using the unpenalised profile cost, followed by a fit on all retained evaluations. The normalisation $\phi_i(1)=1$ identifies the scale with a full-horizon total; it supplies no observations of an unobserved tail. Extrapolation relies on the assumed shared accumulation shape.

The offsets serve only to derive the shape-fitting loss. After fitting $\phi_i$, the objective estimate uses the observed cumulative cost at the evaluation's terminal fidelity $z_j^{\mathrm{end}}$:
\begin{equation}
\widehat J_{i,j}(1)=
\frac{J^{\mathrm{part}}_{i,j}(z_j^{\mathrm{end}})}{\phi_i(z_j^{\mathrm{end}})}.
\label{eq:Sphi_estimate}
\end{equation}
This endpoint estimate can differ from $e^{\widehat c_j}$, which combines all retained samples. At full fidelity, $\phi_i(1)=1$ makes the endpoint estimate equal to the observed total.

\clearpage

\section*{Supporting comparisons}

\begin{table}[h]\centering
\caption{Replicate labels and corresponding numerical random seeds, in the order used in this study.}\label{tab:S1}
\begin{tabular}{lrrrrrr}
\hline
Replicate & 1 & 2 & 3 & 4 & 5 & 6 \\
Original numerical seed & 123 & 345 & 678 & 234 & 567 & 890 \\
\hline
\end{tabular}
\end{table}

\clearpage

\begin{landscape}

\begin{table}[p]
\centering
\caption{Paired results at the nominal $3$~h optimisation-phase solver-time budget. The evaluation crossing the budget counted in full. Initialisation and full-fidelity verification were outside this budget. Counts $n$ include optimisation-phase evaluations only. Hypervolumes and objective minima use the final full-fidelity sets, including shared initialisation-phase evaluations. HV denotes log-objective hypervolume. Ratio and Ratio (log) denote MFBO/SFBO hypervolume ratios for objectives and log-objectives, respectively. The same fixed reference point was used for every replicate and method. The minima of $J_{\mathrm{track}}$ and $J_{\Delta u}$ need not belong to the same controller.}
\label{tab:S2}
\begin{tabular}{lrrrrrrrrrr}
\hline
Replicate & $n_{\mathrm{SF}}$ & $n_{\mathrm{MF}}$ & HV SF & HV MF & Ratio & Ratio (log) & $J_{\mathrm{track}}$ SF & $J_{\mathrm{track}}$ MF & $J_{\Delta u}$ SF & $J_{\Delta u}$ MF \\
\hline
1 & 3 & 149 & 1.440 & 2.903 & 1.1464 & 2.017 & 22{,}954 & 12{,}652 & 0.294 & 0.0271 \\
2 & 4 & 130 & 1.539 & 2.773 & 1.0174 & 1.802 & 12{,}829 & 12{,}829 & 0.856 & 0.0305 \\
3 & 5 & 72 & 1.924 & 2.763 & 1.0120 & 1.436 & 13{,}003 & 12{,}396 & 0.266 & 0.0352 \\
4 & 5 & 14 & 2.245 & 2.886 & 1.0103 & 1.285 & 12{,}981 & 12{,}414 & 0.174 & 0.0317 \\
5 & 4 & 85 & 2.354 & 2.717 & 1.0005 & 1.154 & 12{,}454 & 12{,}454 & 0.143 & 0.0351 \\
6 & 11 & 67 & 2.277 & 2.807 & 1.0073 & 1.233 & 13{,}185 & 12{,}676 & 0.0980 & 0.0326 \\
\hline
\end{tabular}
\end{table}

\end{landscape}

\clearpage

\begin{landscape}

Table~\ref{tab:S3} reports optimisation-phase evaluations per solver hour and the median and interquartile range (IQR) of step time across evaluations. Step time is the solver time of an evaluation divided by its number of control steps. The median evaluation rates across replicates were $26.0$ for MFBO and $1.30$ for SFBO, a ratio of $20.1$.

\begin{table}[h]\centering
\caption{Per-replicate evaluation rate and solver time per control step. SF: SFBO, MF: MFBO optimisation phase; Init.: initialisation phase (shared by the methods of a replicate).}\label{tab:S3}
\begin{tabular}{lrrrrrrrr}
\hline
 & \multicolumn{2}{c}{Evaluations per h} & \multicolumn{6}{c}{Step time (s)} \\
 & & & \multicolumn{2}{c}{SF} & \multicolumn{2}{c}{MF} & \multicolumn{2}{c}{Init.} \\
Replicate & SF & MF & median & IQR & median & IQR & median & IQR \\
\hline
1 & 0.956 & 49.6 & 3.43 & 2.66--3.76 & 0.0675 & 0.0619--0.0745 & 0.758 & 0.723--1.39 \\
2 & 1.13 & 42.3 & 2.42 & 2.09--2.97 & 0.0627 & 0.0575--0.0721 & 1.24 & 0.960--2.13 \\
3 & 1.46 & 23.7 & 2.26 & 1.33--2.54 & 0.0678 & 0.0607--0.0804 & 1.17 & 0.870--1.61 \\
4 & 1.49 & 4.30 & 2.43 & 1.05--2.75 & 0.641 & 0.581--0.833 & 1.13 & 0.842--2.12 \\
5 & 1.11 & 28.3 & 2.79 & 2.38--3.10 & 0.0633 & 0.0588--0.0692 & 1.16 & 0.960--1.25 \\
6 & 3.48 & 22.3 & 0.680 & 0.395--0.960 & 0.116 & 0.0657--0.170 & 0.965 & 0.910--1.19 \\
\hline
\end{tabular}
\end{table}

\end{landscape}

\clearpage

\begin{table}[ht]\centering
\caption{Smoothness at matched tracking requirements. For each method and replicate, the controller with the lowest $J_{\Delta u}$ is selected among the final full-fidelity candidates meeting the tracking limit. The limit is the stated percentage above the benchmark's $J_{\mathrm{track}}$. Eligible counts give the number of replicates with a qualifying controller. Lower $J_{\Delta u}$ counts use strict comparisons of unrounded values where both methods qualify; every nonzero difference counts. Shared controller counts pairs in which both methods select the same initialisation-phase controller. Ratio is the median SFBO/MFBO ratio of $J_{\Delta u}$ over all qualifying pairs, including shared-controller selections. -- denotes no paired comparison.}\label{tab:S4}
\small
\begin{tabular}{rrrrrrrr}
\hline
Limit & \multicolumn{2}{c}{Eligible} & Pairs & \multicolumn{2}{c}{Lower $J_{\Delta u}$} & Shared & Ratio \\
(\%) & SFBO & MFBO & & MFBO & SFBO & controller & \\
\hline
1 & 0 & 0 & 0 & 0 & 0 & 0 & -- \\
2 & 1 & 3 & 1 & 0 & 0 & 1 & 1 \\
5 & 2 & 6 & 2 & 0 & 0 & 2 & 1 \\
10 & 5 & 6 & 5 & 2 & 1 & 2 & 1 \\
25 & 5 & 6 & 5 & 4 & 1 & 0 & 2.85 \\
50 & 5 & 6 & 5 & 5 & 0 & 0 & 8.87 \\
100 & 6 & 6 & 6 & 6 & 0 & 0 & 14.9 \\
\hline
\end{tabular}
\end{table}

\begin{table}[ht]\centering
\caption{Absolute relative errors of extrapolated objectives for the $55$ partial-simulation MFBO candidates selected from the per-replicate estimated Pareto fronts for full-horizon verification, in percent. During search uses the fitted model available when each candidate was evaluated. Final fit re-expresses the same partial trajectories using the final model of its replicate.}\label{tab:S5}
\begin{tabular}{llrr}
\hline
Objective & Model & Median (\%) & Largest (\%) \\
\hline
$J_{\mathrm{track}}$ & During search & 0.815 & 7.66 \\
$J_{\mathrm{track}}$ & Final fit & 0.678 & 7.4 \\
$J_{\Delta u}$ & During search & 2.91 & 19 \\
$J_{\Delta u}$ & Final fit & 2.45 & 19.3 \\
\hline
\end{tabular}
\end{table}

\clearpage

\begin{table}[ht]\centering
\caption{Held-out extrapolation check at every assessed fidelity. Each row summarises $32$ complete SFBO evaluations, truncated retrospectively and extrapolated using the final cumulative-cost model of their replicate. Entries are ratios of estimated to full-horizon objective values. These evaluations never entered a fit.}\label{tab:S6}
\begin{tabular}{clrr}
\hline
Fidelity $z$ & Objective & Median ratio & $5$--$95\%$ range \\
\hline
0.300 & $J_{\mathrm{track}}$ & 1.136 & 0.6992--1.455 \\
0.300 & $J_{\Delta u}$ & 0.9251 & 0.2235--1.856 \\
0.350 & $J_{\mathrm{track}}$ & 1.131 & 0.7162--1.369 \\
0.350 & $J_{\Delta u}$ & 0.9605 & 0.3232--1.716 \\
0.400 & $J_{\mathrm{track}}$ & 1.122 & 0.7332--1.295 \\
0.400 & $J_{\Delta u}$ & 0.9526 & 0.3928--1.557 \\
0.450 & $J_{\mathrm{track}}$ & 1.108 & 0.7504--1.231 \\
0.450 & $J_{\Delta u}$ & 0.9503 & 0.4252--1.448 \\
0.500 & $J_{\mathrm{track}}$ & 1.093 & 0.7685--1.176 \\
0.500 & $J_{\Delta u}$ & 0.9875 & 0.4702--1.387 \\
0.550 & $J_{\mathrm{track}}$ & 1.077 & 0.7879--1.131 \\
0.550 & $J_{\Delta u}$ & 0.9765 & 0.4991--1.3 \\
0.600 & $J_{\mathrm{track}}$ & 1.06 & 0.8086--1.095 \\
0.600 & $J_{\Delta u}$ & 0.9466 & 0.5127--1.228 \\
0.650 & $J_{\mathrm{track}}$ & 1.042 & 0.8306--1.067 \\
0.650 & $J_{\Delta u}$ & 0.9619 & 0.5641--1.171 \\
0.700 & $J_{\mathrm{track}}$ & 1.028 & 0.8531--1.045 \\
0.700 & $J_{\Delta u}$ & 0.9565 & 0.6294--1.127 \\
0.750 & $J_{\mathrm{track}}$ & 1.017 & 0.8763--1.028 \\
0.750 & $J_{\Delta u}$ & 0.9591 & 0.7156--1.114 \\
0.800 & $J_{\mathrm{track}}$ & 1.009 & 0.8998--1.016 \\
0.800 & $J_{\Delta u}$ & 0.9785 & 0.7694--1.075 \\
0.850 & $J_{\mathrm{track}}$ & 1.004 & 0.924--1.008 \\
0.850 & $J_{\Delta u}$ & 0.9755 & 0.8071--1.074 \\
0.899 & $J_{\mathrm{track}}$ & 1.001 & 0.949--1.003 \\
0.899 & $J_{\Delta u}$ & 0.9705 & 0.8488--1.041 \\
0.900 & $J_{\mathrm{track}}$ & 1.001 & 0.9489--1.003 \\
0.900 & $J_{\Delta u}$ & 0.9695 & 0.8486--1.04 \\
0.950 & $J_{\mathrm{track}}$ & 0.9998 & 0.9744--1.001 \\
0.950 & $J_{\Delta u}$ & 0.9789 & 0.9025--1.02 \\
1.000 & $J_{\mathrm{track}}$ & 1 & 1--1 \\
1.000 & $J_{\Delta u}$ & 1 & 1--1 \\
\hline
\end{tabular}
\end{table}

\clearpage

\begin{figure}[ht]\centering
\includegraphics[width=\linewidth]{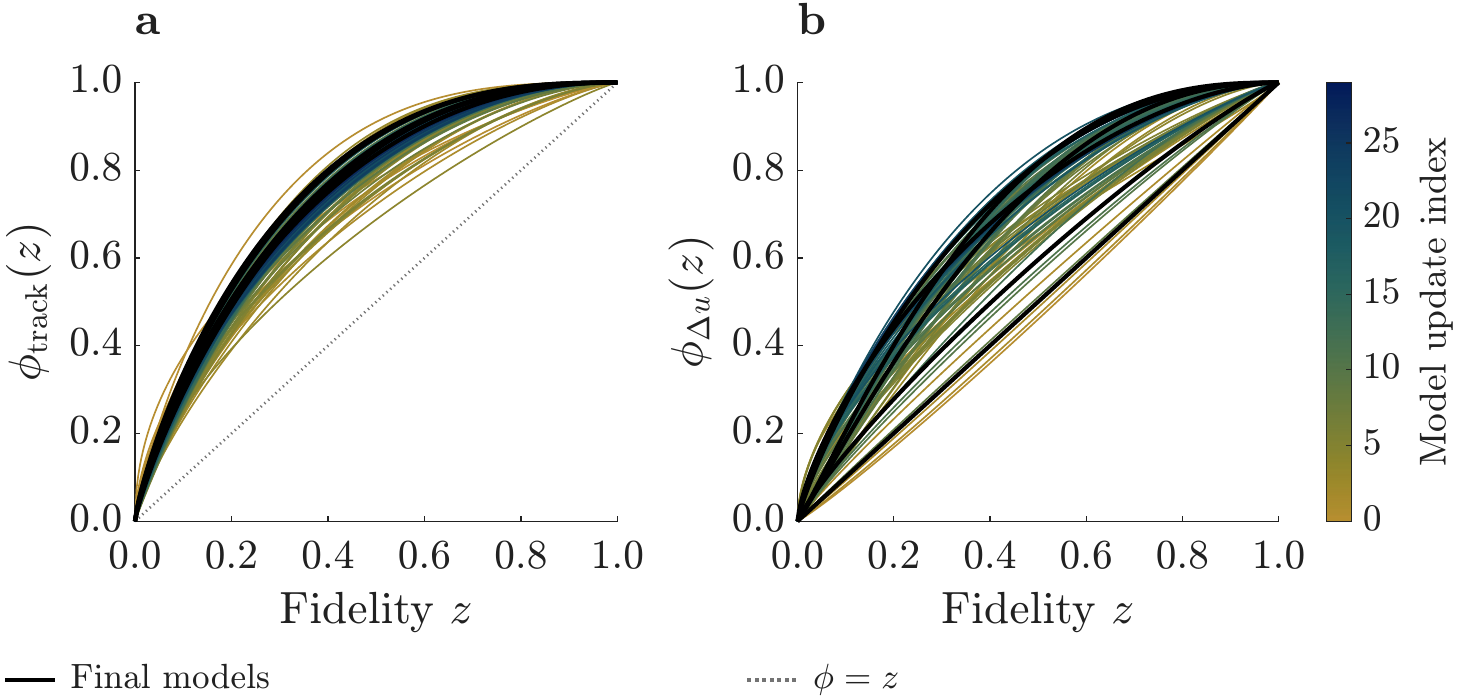}
\caption{Cumulative-cost models fitted during MFBO for tracking cost (a) and input variation (b), pooled over the six replicates. Coloured curves show the initial and subsequent fits, coloured by their model update index within each replicate and drawn from earliest to latest. Replicates completed different numbers of model updates. Black curves show each replicate's final model and the grey dotted line denotes $\phi=z$.}\label{fig:S1}
\end{figure}

The fitted profiles in Figure~\ref{fig:S1} were close to the identity for input variation in Replicates~4 and~6. In Replicate~4, strong cross-validation regularisation ($\lambda=10^2$) returned $a=b=1$, so the data did not determine a distinct accumulation profile. In Replicate~6, weak regularisation ($\lambda=10^{-2}$) gave $a=0.858$ and $b=1.137$, so the near-linear shape came from the data.

\clearpage

\begin{figure}[p]\centering
\includegraphics[width=\linewidth,height=0.84\textheight,keepaspectratio]{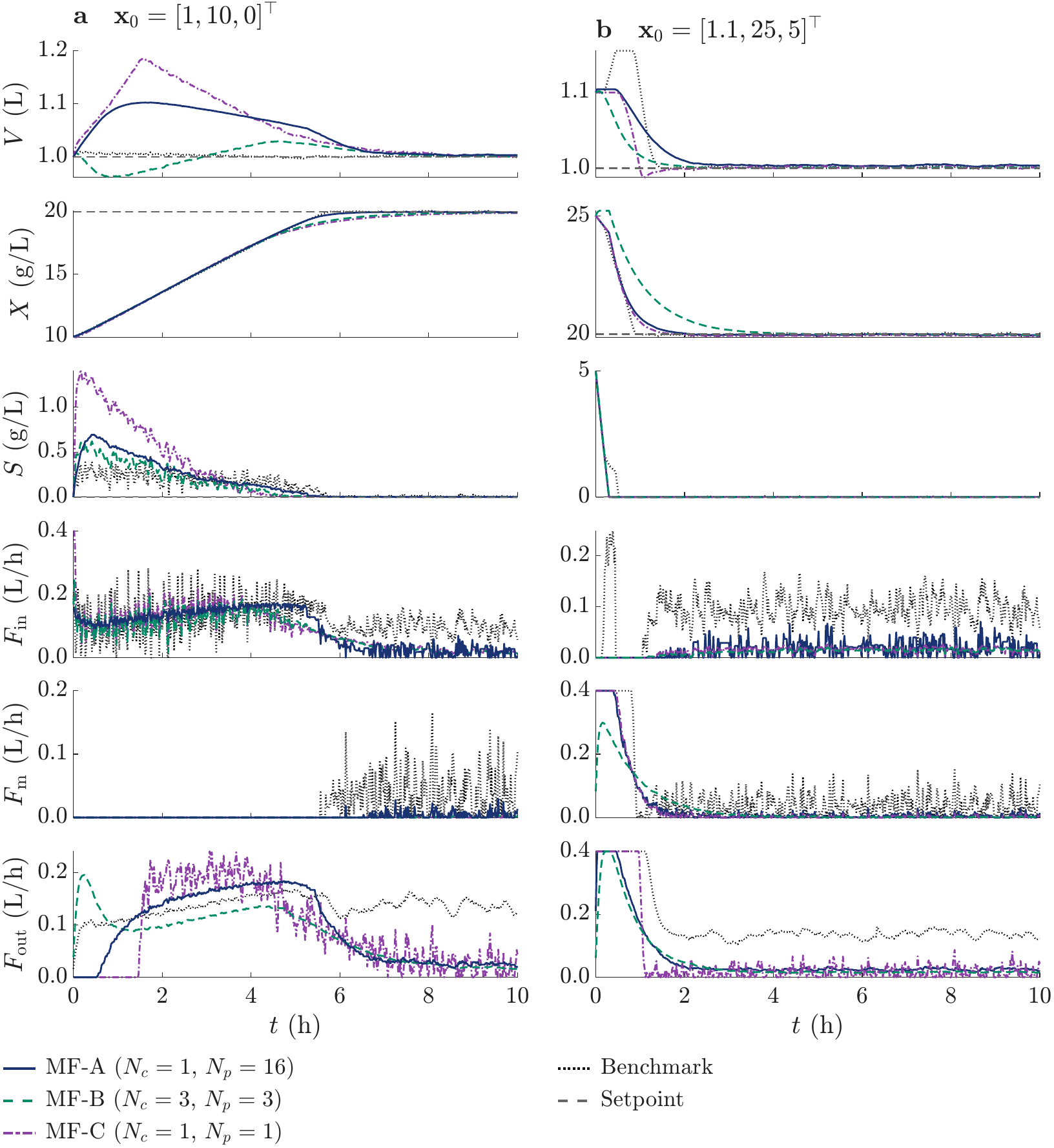}
\caption{Complete state and input trajectories of the benchmark and the three near-benchmark MFBO controllers of the main-text table, under both initial-condition scenarios. The benchmark is black dotted and the setpoints are grey dashed.}\label{fig:S2}
\end{figure}

\clearpage

\begin{table}[ht]\centering
\caption{Within-controller effect of changing from case~1 to case~2 on the unseen schedule. Controllers are grouped by origin, with the four shared initialisation controllers counted separately. Ratios are medians of the individual case-2/case-1 cost ratios. The last two columns count controllers with a lower cost in case~2.}\label{tab:S7}
\small
\begin{tabular}{lrrrrr}
\hline
Origin & $n$ & Ratio $J_X$ & Ratio $J_{\Delta u}$ & Lower $J_X$ & Lower $J_{\Delta u}$ \\
\hline
SFBO & 12 & 1.04 & 2.05 & 5 & 0 \\
MFBO & 46 & 1.04 & 1.45 & 20 & 1 \\
Initialisation & 4 & 1.04 & 1 & 1 & 2 \\
Benchmark & 1 & 1.09 & 0.825 & 0 & 1 \\
\hline
\end{tabular}
\end{table}

\clearpage

\begin{figure}[p]\centering
\includegraphics[width=\linewidth,height=0.84\textheight,keepaspectratio]{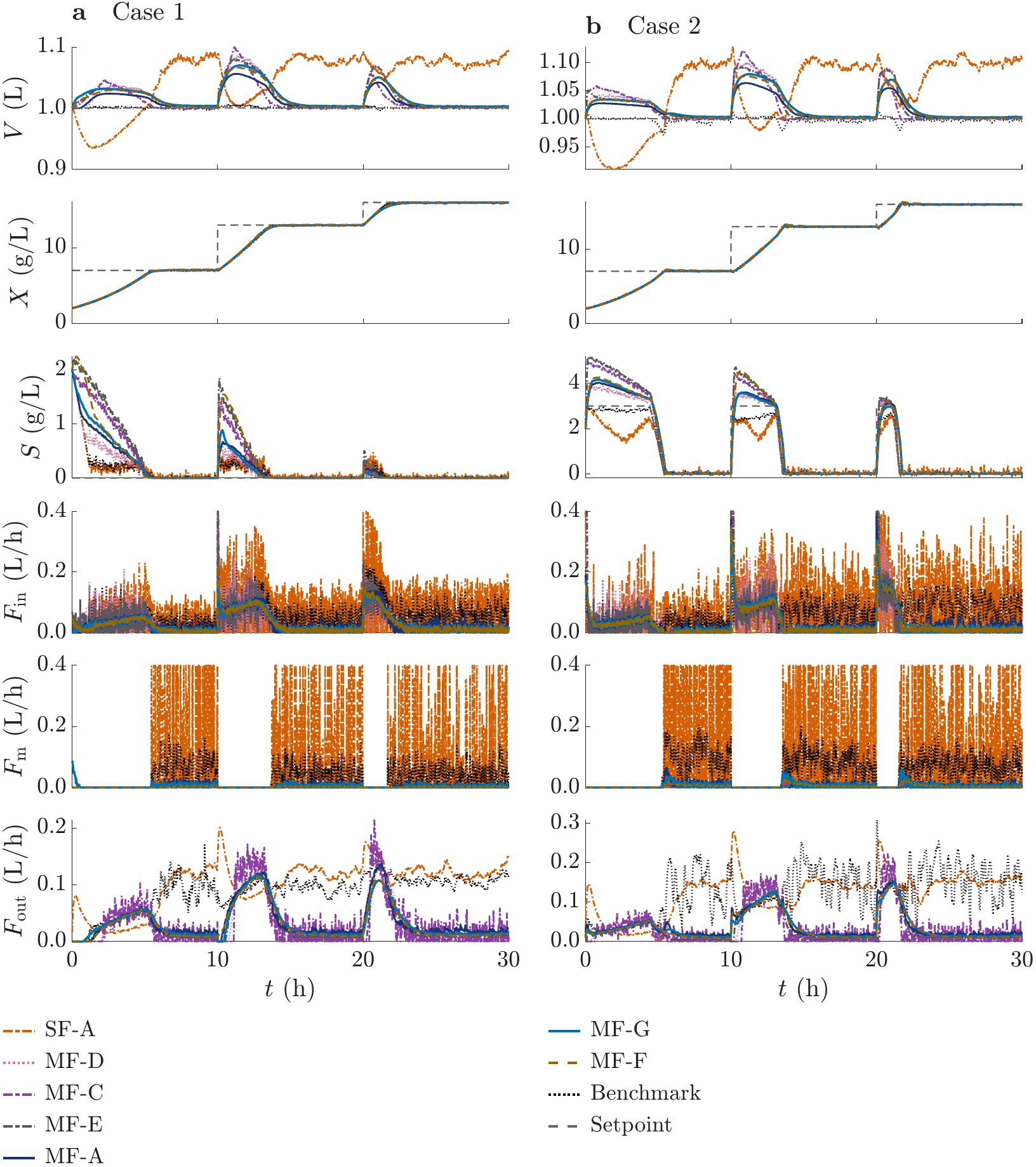}
\caption{Complete schedule trajectories under both substrate policies. The five case-1 controllers that dominate the benchmark and meet the volume criterion, the closest-tracking controller of each method in case~1, and the benchmark are shown under both cases. Publication labels are defined in Table~\ref{tab:S8}.}\label{fig:S3}
\end{figure}

\clearpage

\begin{table}[h]\centering
\caption{Publication controller labels and their archived evaluations. Evaluation numbers identify records within the stated replicate and method; they are not comparable search iteration counts.}\label{tab:S8}
\begin{tabular}{llrr}
\hline
Controller & Method & Replicate & Archived evaluation \\
\hline
MF-A & MF & 4 & 14 \\
MF-B & MF & 1 & 20 \\
MF-C & MF & 3 & 50 \\
MF-D & MF & 3 & 55 \\
MF-E & MF & 3 & 64 \\
MF-F & MF & 4 & 19 \\
MF-G & MF & 4 & 16 \\
MF-H & MF & 3 & 24 \\
SF-A & SF & 4 & 8 \\
SF-B & SF & 5 & 6 \\
\hline
\end{tabular}
\end{table}

\begin{table}[ht]\centering
\caption{Schedule step times for every replicate and both substrate-reference cases. Entries are medians over the method's frontier controllers of each controller's median computation time per control step. Counts $n$ include shared initialisation controllers belonging to the method's front. Pooled rows combine the controllers across all six replicates before taking the median. Ratio is SFBO/MFBO. The benchmark row reports its own median step time.}\label{tab:S9}
\small
\begin{tabular}{clrrrrr}
\hline
Case & Replicate & $n_{\mathrm{SF}}$ & $n_{\mathrm{MF}}$ & SFBO (s) & MFBO (s) & Ratio \\
\hline
1 & 1 & 3 & 12 & 0.775 & 0.0303 & 25.6 \\
1 & 2 & 2 & 7 & 1.25 & 0.0316 & 39.6 \\
1 & 3 & 2 & 11 & 0.92 & 0.032 & 28.8 \\
1 & 4 & 4 & 4 & 0.626 & 0.402 & 1.56 \\
1 & 5 & 2 & 6 & 1.38 & 0.0333 & 41.5 \\
1 & 6 & 3 & 8 & 0.228 & 0.0793 & 2.87 \\
1 & Pooled & 16 & 48 & 0.781 & 0.0332 & 23.5 \\
1 & Benchmark & -- & -- & \multicolumn{2}{c}{4.67} & -- \\
2 & 1 & 3 & 12 & 0.495 & 0.0318 & 15.6 \\
2 & 2 & 2 & 7 & 1.06 & 0.0331 & 32 \\
2 & 3 & 2 & 11 & 0.914 & 0.0289 & 31.6 \\
2 & 4 & 4 & 4 & 0.665 & 0.492 & 1.35 \\
2 & 5 & 2 & 6 & 1.43 & 0.0341 & 41.9 \\
2 & 6 & 3 & 8 & 0.25 & 0.0923 & 2.71 \\
2 & Pooled & 16 & 48 & 0.682 & 0.0345 & 19.8 \\
2 & Benchmark & -- & -- & \multicolumn{2}{c}{1.24} & -- \\
\hline
\end{tabular}
\end{table}


\begin{tikzpicture}[
  x=1cm, y=1cm,
  every node/.append style={scale=0.5},
  box/.style={draw=MF, fill=MFfill, line width=0.8pt, rounded corners=3pt},
  gbox/.style={draw=DOE, fill=DOEfill, line width=0.8pt, rounded corners=3pt},
  arr/.style={-{Latex[length=1.6mm,width=1.3mm]}, line width=0.8pt},
  lab/.style={font=\smalltxt, inner sep=1pt},
  txt/.style={font=\body, align=left, anchor=north west, inner sep=0pt},
]
\path[use as bounding box] (0,0) rectangle (13,5.2);

\def\LA{0.08}  \def\LB{3.00}    
\def\RA{3.14}  \def\RB{10.50}   
\def\AA{3.28}  \def\AB{6.36}    
\def\BA{6.60}  \def\BB{10.36}   
\def\VA{10.64} \def\VB{12.92}   
\def\TA{2.74}  \def\TB{4.66}    
\def\DA{0.56}  \def\DB{2.48}    
\def\AC{4.82}  \def\BC{8.48}  \def\VC{11.78}  

\draw[DOE, line width=0.8pt, dash pattern=on 4pt off 3pt, rounded corners=4pt]
  (\RA,0.08) rectangle (\RB,5.12);
\node[font=\body, anchor=north] at ({(\RA+\RB)/2},5.06)
  {\ttl{Optimisation phase}: loop until 3~h of solver time is spent};

\draw[gbox] (\LA,2.78) rectangle (\LB,5.12);
\node[anchor=north] at ({(\LA+\LB)/2},5.04) {\ttl{Decision vector}};
\node[font=\body, anchor=north west, inner sep=0pt] at (\LA+0.14,4.46) {$
  \bm{\theta}=\big[\,\underbrace{z}_{\text{fidelity}},\
  \underbrace{\theta_p,\,\theta_m}_{\text{horizons}},$};
\node[font=\body, anchor=north west, inner sep=0pt] at (\LA+0.56,3.78) {$
  \underbrace{q_2,\,q_3,\,r_{\Delta u,1:3}}_{\log_{10}\text{ weights}}\,\big]$};

\draw[gbox] (\LA,0.08) rectangle (\LB,2.50);
\node[anchor=north] at ({(\LA+\LB)/2},2.42) {\ttl{Sobol initialisation}};
\node[txt] at (\LA+0.14,1.98)
  {5 Sobol points at $z=1$\\[3pt]
   MFBO adds truncated\\copies of each at\\$z\in\{0.25,\,0.5,\,0.75\}$\\[3pt]
   \textit{not charged to the budget}};

\draw[box] (\AA,\DA) rectangle (\AB,\DB);
\node[anchor=north] at (\AC,\DB-0.08) {\ttl{Refit $\bm{\phi}$}};
\node[txt] at (\AA+0.14,\DB-0.48)
  {$\phi_i(z)=I_z(a_i,\,b_i)$\\[3pt]
   every 5 iterations, from\\cumulative-cost curves;\\
   stored $J_i$ re-estimated};

\draw[box] (\AA,\TA) rectangle (\AB,\TB);
\node[anchor=north] at (\AC,\TB-0.08) {\ttl{Gaussian processes}};
\node[txt] at (\AA+0.14,\TB-0.50)
  {$\mathcal{M}_{\mathrm{obj}}:\ \bm{\theta}\mapsto-\mathbf{J}$\\[4pt]
   $\mathcal{M}_{\log t}:\ \bm{\theta}\mapsto\log t$\\[4pt]
   $t$: solver time};

\draw[box] (\BA,\TA) rectangle (\BB,\TB);
\node[anchor=north] at (\BC,\TB-0.08) {\ttl{Acquisition function}};
\node[font=\body, anchor=north] at (\BC,\TB-0.46) {$\begin{aligned}
  \log\alpha(\bm{\theta}) = {}&\mathrm{qLogNEHVI}(\bm{\theta})\\
  &+\log a_z(z)-\log\mathbb{E}[t(\bm{\theta})]
  \end{aligned}$};
\node[txt, font=\smalltxt] at (\BA+0.14,\TA+0.56)
  {$a_z$: bias towards $z=1$\\$\mathbb{E}[t]$: predicted solver time};

\draw[box] (\BA,\DA) rectangle (\BB,\DB);
\node[anchor=north] at (\BC,\DB-0.08) {\ttl{Truncated evaluation}};
\node[txt] at (\BA+0.14,\DB-0.50)
  {NMPC simulated for\\the first $10z$~h of 10~h\\[5pt]
   $J_i=J_i^{\mathrm{part}}/\phi_i(z)$};
\begin{scope}[shift={(\BB-1.12,\DA+0.30)}, x=0.92cm, y=0.92cm]
  \draw[line width=0.6pt] (0,1.08) -- (0,0) -- (1.08,0);
  \draw[MF, line width=1.2pt, domain=0:0.55, samples=40, smooth]
    plot (\x,{(\x)^0.55});
  \draw[MF, line width=1.0pt, dash pattern=on 2pt off 1.5pt, domain=0.55:1,
        samples=20, smooth] plot (\x,{(\x)^0.55});
  \fill[MF] (0.55,{0.55^0.55}) circle (1.3pt);
  \draw[MF, fill=white, line width=0.8pt] (1,1) circle (1.4pt);
  \draw[line width=0.6pt] (0.55,0) -- (0.55,-0.06);
  \node[lab, anchor=north] at (0.55,-0.08) {$z$};
  \node[lab, anchor=north] at (1,-0.08) {$1$};
  \node[lab, anchor=north west] at (0.54,{0.55^0.55-0.02}) {$J^{\mathrm{part}}$};
  \node[lab, anchor=east] at (0.94,1.0) {$J$};
\end{scope}

\node[draw, fill=white, line width=0.8pt, rounded corners=2pt, font=\smalltxt,
      align=center, inner sep=2.5pt] (chk) at (\VC,1.52)
  {solver time\\$<3$~h?};

\draw[box] (\VA,2.30) rectangle (\VB,5.12);
\node[anchor=north] at (\VC,5.04) {\ttl{Verification}};
\node[txt, font=\smalltxt] at (\VA+0.12,4.62)
  {front points with\\$z<1$ rerun at $z=1$\\\textit{(not charged)}};
\node[font=\smalltxt\bfseries, anchor=north] at (\VC,3.70) {Pareto set at $\bm{z=1}$};
\begin{scope}[shift={(\VA+0.42,2.54)}, x=1cm, y=1cm]
  \draw[line width=0.6pt] (0,0.84) -- (0,0) -- (1.66,0);
  \node[lab, anchor=west] at (0.06,0.86) {$J_{\Delta u}$};
  \node[lab, anchor=south east] at (1.70,0.02) {$J_{\mathrm{track}}$};
  \foreach \p in {(0.62,0.70),(0.98,0.52),(1.26,0.66),(1.48,0.40)}
    \fill[DOE!70] \p circle (1.1pt);
  \draw[MF, line width=0.8pt]
    (0.14,0.62) -- (0.30,0.62) -- (0.30,0.44) -- (0.56,0.44) -- (0.56,0.30)
    -- (0.90,0.30) -- (0.90,0.16);
  \foreach \p in {(0.14,0.62),(0.30,0.44),(0.56,0.30),(0.90,0.16)}
    \fill[MF] \p circle (1.3pt);
\end{scope}

\draw[arr] ({(\LA+\LB)/2},2.78) -- ({(\LA+\LB)/2},2.50);
\draw[arr] (\LB,1.30) -- (\AA,1.30);
\draw[arr] (\AC,\DB) -- (\AC,\TA);
\draw[arr] (\AB,3.70) -- (\BA,3.70);
\draw[arr] (\BC,\TA) -- node[lab, right, xshift=3pt] {next $\bm{\theta}$} (\BC,\DB);
\draw[arr] (\BB,1.52) -- (chk.west);
\draw[arr] (chk.north) -- node[lab, right, xshift=1pt] {no} (\VC,2.30);
\draw[arr] (chk.south) -- (\VC,0.30) -- node[lab, above, pos=0.08] {yes}
  (\AC,0.30) -- (\AC,\DA);
\end{tikzpicture}